\documentclass{article}
\usepackage{arxiv}
\usepackage{graphicx}
\usepackage[subrefformat=parens,labelformat=parens]{subcaption}
\usepackage{authblk}
\usepackage{amsmath}
\usepackage{amsfonts}
\usepackage{amssymb}
\usepackage{amsbsy}
\usepackage{amsthm}
\usepackage{comment}
\usepackage{amsmath}

\usepackage[ruled, vlined]{algorithm2e}
\usepackage{bbm}
\usepackage{wrapfig}
\usepackage{booktabs}
\usepackage{multirow}
\usepackage{wrapfig,lipsum,booktabs}
\usepackage{hyperref}

\usepackage{natbib}

\usepackage{booktabs}
\usepackage{comment}
\usepackage{multirow} 

\usepackage{amsmath,amsfonts,bm}

\def\eqref#1{equation~\ref{#1}}

\def\1{\bm{1}}

\def\va{{\bm{a}}}
\def\vb{{\bm{b}}}

\def\vh{{\bm{h}}}

\def\vp{{\bm{p}}}

\def\vr{{\bm{r}}}

\def\vu{{\bm{u}}}
\def\vv{{\bm{v}}}

\def\vx{{\bm{x}}}
\def\vy{{\bm{y}}}
\def\vz{{\bm{z}}}

\DeclareMathAlphabet{\mathsfit}{\encodingdefault}{\sfdefault}{m}{sl}
\SetMathAlphabet{\mathsfit}{bold}{\encodingdefault}{\sfdefault}{bx}{n}

\usepackage{longtable}
\usepackage{hyperref}
\usepackage{url}
\usepackage{mathtools}

\usepackage{array}
\usepackage{booktabs}
\usepackage{longtable}
\usepackage{ragged2e}
\usepackage{caption}

\newcolumntype{L}[1]{%
  >{\RaggedRight\arraybackslash}p{#1}%
}
\newlength{\grnwidth}

\begin{document}

\title{\Large 
MeCoGen: Mechanistically Conditioned Generative Forecasting of Single-Cell Dynamics
}

\author[1]{Yuming Zeng}
\author[  ~,1]{Wei Xie\thanks{Corresponding author: w.xie@northeastern.edu}}
\author[2]{Xiaojun Lian}
\affil[1]{Northeastern University, Boston, MA 02115, USA}
\affil[2]{Pennsylvania State University, University Park, PA 16802, USA}

\maketitle

\section*{ABSTRACT}
Forecasting single-cell populations beyond the observed time horizon is challenging because cellular states and regulatory programs can transition into unseen regimes, particularly during iPSC differentiation, while observations are limited to heterogeneous, unpaired population snapshots. We identify a fundamental conditioning bottleneck: although modern generative models can represent complex transcriptional distributions, they require reliable future biological conditions for accurate long-horizon forecasting. To address this challenge, we introduce MeCoGen (Mechanistically Conditioned Generation), a mechanistic-data-driven hybrid framework for single-cell forecasting. MeCoGen uses a stochastic mechanistic model informed by core regulatory genes and interactions to predict a biologically structured future state capturing regulatory dynamics and developmental progression. This state conditions a generative model that synthesizes future high-dimensional transcriptomic profiles. To capture the sparse and stochastic nature of single-cell expression, the generator separately learns gene occurrence and expression magnitude using discrete diffusion and conditional flow matching, respectively. We evaluate MeCoGen on three temporal single-cell systems spanning differentiation and cellular reprogramming. MeCoGen consistently outperforms recent temporal forecasting baselines, while controlled conditioning experiments demonstrate that mechanistically predicted future states substantially improve long-horizon predictions over purely data-driven extrapolation. Ablation studies further demonstrate the importance of biologically grounded regulatory interactions and state-dependent developmental dynamics, as well as the complementary roles of occurrence and positive-expression magnitude modeling in preserving distributional and gene-wise fidelity.

\section{Introduction}
\label{sec:introduction}

Induced pluripotent stem cell (iPSC) differentiation and cellular reprogramming are highly dynamic processes shaped by both cell-intrinsic regulatory programs and cell-to-cell interactions, which jointly drive lineage specification and population heterogeneity. Time-resolved single-cell RNA sequencing (scRNA-seq) captures these dynamics as destructive, unpaired snapshots of evolving populations rather than longitudinal measurements of individual cells \citep{weinreb2018fundamental,schiebinger2019wot,tong2020trajectorynet,herbach2017mechanistic}.
Consequently, inferring underlying spatiotemporal dynamics is fundamentally underdetermined \citep{weinreb2018fundamental}, with the challenge becoming even more pronounced for \emph{out-of-time forecasting}, where future cell-state distributions must be predicted beyond the observed time horizon.
Although optimal transport, neural ODE/SDE, diffusion, and flow-based approaches have significantly advanced temporal modeling of single-cell dynamics \citep{schiebinger2019wot,tong2020trajectorynet,huguet2022mioflow,yeo2021prescient,zhang2024scnode,jiang2024pisde,vinyard2025scdiffeq,tong2024sf2m,luo2024scdiffusion,palma2025cfgen}, reliable extrapolation remains challenging due to compounding forecast errors and interaction-driven distribution shifts \citep{zhang2024scnode,jiang2024pisde}.

A key challenge is that cellular dynamics evolve as cells progress through
\emph{developmental states}, corresponding to distinct regulatory programs reflected in gene-expression patterns.
This motivates representing cellular state with a compact set of mechanistically linked regulatory genes and extrapolating this core before generating the full transcriptome.
In generative forecasting, this state is unobserved at future time points and must be extrapolated before full transcriptomes can be generated.
Purely data-driven approaches are vulnerable to distribution shift because cells may enter regulatory regimes that are sparsely represented or absent from the training window.
Errors in state extrapolation therefore propagate to downstream predictions, creating a \emph{conditioning bottleneck} that limits long-horizon forecasting.
Reliable out-of-time prediction thus requires not only an expressive generator but also a biologically grounded state representation whose dynamics remain predictive beyond the observed horizon.
Existing latent ODE/SDE and probabilistic temporal models \citep{yeo2021prescient,zhang2024scnode,jiang2024pisde} typically learn both state dynamics and generative mappings directly from observational data, limiting robustness under distribution shift.

Existing mechanistic models provide complementary structure for extrapolating future cellular states.
Stochastic gene regulatory network (GRN) models capture regulatory interactions, transcriptional noise, and state-dependent dynamics
\citep{herbach2017mechanistic,ventre2021cardamom,ventre2023one,
dibaeinia2020sergio,cannoodt2021dyngen},
but typically describe only a subset of the transcriptome. This motivates a hybrid strategy: \emph{extrapolate structured biological dynamics mechanistically and generate unresolved high-dimensional variation conditionally}.

\begin{figure}
    \centering
    \includegraphics[width=\linewidth]{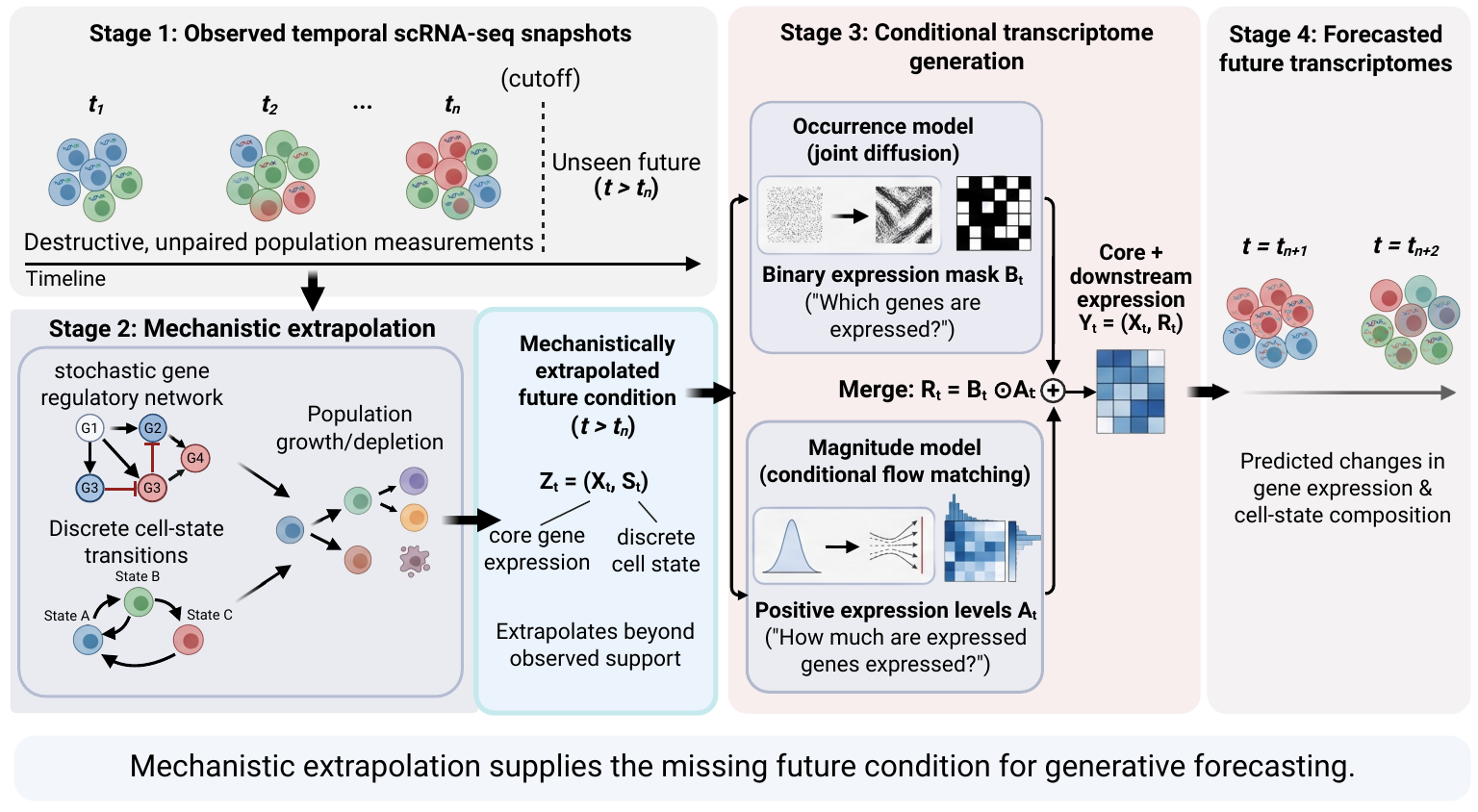}
    \caption{MeCoGen for out-of-time single-cell distribution forecasting.
MeCoGen extrapolates a biologically structured future condition
$\vz_t=(\vx_t,s_t)$ using mechanistic dynamics and conditionally generates
the future transcriptome through joint modeling of gene occurrence and
positive-expression magnitude.}
    \label{fig:mecogen_overview}
\end{figure}

Based on this principle, we introduce \textbf{MeCoGen}
(\textbf{Me}chanistically \textbf{Co}nditioned \textbf{Gen}eration),
a hybrid mechanistic--data-driven framework for out-of-time single-cell
forecasting (Figure~\ref{fig:mecogen_overview}).
MeCoGen represents cellular state using a compact mechanistic core comprising regulatory genes linked by prior GRN knowledge and a discrete developmental stage.
A stochastic mechanistic model extrapolates this core beyond the observation window by modeling regulatory interactions, state-dependent kinetics, transcriptional stochasticity, developmental-state transitions, and population dynamics.
The resulting future core-state distribution conditions a high-dimensional generator that reconstructs the extended transcriptomic profile.
Thus, MeCoGen uses mechanistic structure for extrapolation while learning
unresolved transcriptomic variation from data.


We further exploit the established hurdle-like structure of single-cell
expression, distinguishing gene occurrence from positive-expression magnitude
\citep{finak2015mast}.
For each gene, occurrence (whether it is expressed) and magnitude (how strongly
it is expressed when active) capture distinct sources of variation.
Instead of modeling both with a single continuous objective, we assign them
distinct but coupled generative processes while preserving multigene
dependencies within each component.
Conditional discrete diffusion captures joint binary occurrence patterns
\citep{austin2021structured}, whereas conditional flow matching models joint
positive-expression magnitudes \citep{lipman2023flow}.
This hybrid formulation aligns each component with its
natural statistical domain, improving preservation of both sparsity structure
and continuous expression variation.

We evaluate MeCoGen on branching human iPSC-to-cardiomyocyte differentiation, mouse
fibroblast reprogramming, and human pancreatic endocrine differentiation.
Across all three systems, MeCoGen consistently improves out-of-time forecasting over recent temporal single-cell baselines across multiple distributional metrics.
Conditioning ablations support the proposed conditioning bottleneck: at the longest iPSC-CM forecast horizon, mechanistic conditioning reduces state-distribution error by 82\% and full-panel MMD and Energy distance by approximately 70\% relative to data-driven conditioning under matched M3 calibration.
Generator ablations further demonstrate the benefit of separately modeling gene occurrence and positive-expression magnitude.

Our contributions are threefold:
1) We formulate out-of-time single-cell prediction as a
\emph{conditioning-limited generative extrapolation} problem and propose mechanistic future conditioning to improve extrapolation beyond observed support.
2) We develop a stochastic structured-state model that extrapolates regulatory
and developmental dynamics and provides explicit future-state conditioning for transcriptome generation.
3) We develop a structure-aware conditional generator that instantiates the
occurrence--magnitude decomposition with joint discrete diffusion and
conditional flow matching, yielding consistent improvements across three
temporal single-cell systems.

\section{Related Work}
\label{sec:related_work}

\textbf{Temporal single-cell dynamics and forecasting.}
Because scRNA-seq provides destructive population snapshots, many methods infer
developmental dynamics from cross-sectional data
\citep{weinreb2018fundamental}.
Trajectory inference and RNA-velocity approaches recover cell-state ordering,
branching structure, fate probabilities, or local transition directions within
the observed manifold
\citep{trapnell2014monocle,qiu2017monocle2,haghverdi2016dpt,
street2018slingshot,setty2019palantir,wolf2019paga,saelens2019comparison,
lamanno2018velocity,bergen2020scvelo,qiu2022dynamo,lange2022cellrank,
li2023sctour,gorin2022velocity}.
Population-level approaches based on optimal transport and continuous flows
primarily reconstruct trajectories or interpolate between observed populations
\citep{schiebinger2019wot,tong2020trajectorynet,huguet2022mioflow,
klein2025moscot,sha2024tigon,tong2024sf2m}.
A complementary line of work directly models temporal prediction and
extrapolation using neural ODE/SDEs, latent stochastic processes, and related
generative formulations
\citep{yeo2021prescient,zhang2024scnode,jiang2024pisde,
vinyard2025scdiffeq,jiang2026scimf,balik2026modeling,
bintayyash2021gpcounts,woicik2023sagittarius}.
Despite this progress, robust prediction beyond the final observed time point
remains challenging as forecast horizons extend and cellular populations enter
poorly observed regimes
\citep{zhang2024scnode,jiang2024pisde}.

\textbf{Mechanistic and biology-informed modeling.}
Mechanistic models encode gene regulation through stochastic kinetics, promoter switching, and transcriptional bursting
\citep{gillespie1977ssa,peccoud1995twostate,raj2006bursting,
shahrezaei2008bursting,suter2011bursting,munsky2012noise}.
Models such as HARISSA and CARDAMOM infer GRN dynamics from temporal single-cell data and enable forward simulation
\citep{herbach2017mechanistic,ventre2021cardamom,ventre2023one}, while related frameworks incorporate regulatory, pathway, or graph-based biological priors
\citep{dibaeinia2020sergio,cannoodt2021dyngen,aibar2017scenic,fortelny2020kpnn,roohani2024gears,fournie2026mechanisticbridge}.
These approaches provide interpretable and biologically grounded dynamics, but typically operate on a restricted set of genes and do not model the full transcriptome.

\textbf{Single-cell generation and conditioning.}
Single-cell generative models capture count structure and cellular heterogeneity using probabilistic latent-variable models, autoencoders, adversarial methods, statistical simulators, and diffusion or flow-based models
\citep{risso2018zinbwave,eraslan2019dca,lopez2018scvi,gayoso2021totalvi,
ashuach2023multivi,marouf2020scgan,sun2021scdesign2,song2024scdesign3,
luo2024scdiffusion,palma2025cfgen}.
Conditional models predict cellular responses to perturbations, treatments, and interventions
\citep{lotfollahi2019scgen,lotfollahi2023cpa,hetzel2022chemcpa,
bunne2023cellot,roohani2024gears}, while foundation models learn transferable cellular representations
\citep{lotfollahi2022scarches,theodoris2023geneformer,cui2024scgpt,
hao2024scfoundation}.

\section{Preliminaries}
\label{sec:preliminaries}

\paragraph{Conditional discrete diffusion.}
Discrete diffusion models define a Markov corruption process over discrete variables and learn a reverse denoising process
\citep{austin2021structured}.
Let $X_0$ denote a discrete sample and $C$ a conditioning variable.
The forward process is specified by transition matrices
$\{Q_k\}_{k=1}^{K}$, where
$q_k(X_k=j\mid X_{k-1}=i)=[Q_k]_{ij}$.
It factorizes as
$q(X_{1:K}\mid X_0)=\prod_{k=1}^{K}q_k(X_k\mid X_{k-1})$,
progressively transforming the data distribution of $X_0$ toward a simple reference
distribution.
Conditional generation uses the learned reverse process
$p_\theta(X_{0:K-1}\mid X_K,C)
=\prod_{k=1}^{K}p_\theta(X_{k-1}\mid X_k,C)$, 
which generates samples by iteratively denoising from the reference distribution.

\paragraph{Conditional flow matching.}
Conditional flow matching (CFM)
learns a vector field that transports a source distribution
$p_0$ to a target distribution $p_1(\cdot\mid C)$ conditioned on $C$ \citep{lipman2023flow,tong2024improving}.
Given samples $U_0\sim p_0$ and $U_1\sim p_1(\cdot\mid C)$, CFM constructs the optimal-transport (OT) inspired interpolation
$U_\tau=(1-\tau)U_0+\tau U_1$, $\tau\in[0,1]$, with velocity $U_1-U_0$. A conditional vector field $v_\psi(U_\tau,\tau;C)$ is trained via
\begin{equation}
    \mathcal L_{\mathrm{CFM}}
    =
    \mathbb E
    \left[
        \left\|
        v_\psi(U_\tau,\tau;C)
        -
        (U_1-U_0)
        \right\|_2^2
    \right]
    \label{eq:prelim_cfm}
\end{equation}
encouraging the learned dynamics to follow the transport path.
Generation samples $U_0\sim p_0$ and integrates
$dU_\tau/d\tau=v_\psi(U_\tau,\tau;C)$ from $\tau=0$ to $1$.


\section{Hybrid Mechanistic--Generative Forecasting}
\label{sec:method}

MeCoGen follows a simple principle:
\emph{extrapolate structured biological dynamics of core genes mechanistically and generate unresolved high-dimensional variation conditionally}.
The framework comprises two coupled components.
First, a compact mechanistic core consists of regulatory genes linked by prior gene-regulatory knowledge and a discrete developmental state summarizing cellular progression.
A stochastic multiscale model extrapolates this core beyond the observation window by modeling regulatory interactions, state-dependent kinetics, transcriptional stochasticity, developmental-state transitions, and population dynamics.

Second, the predicted core-state distribution conditions a high-dimensional transcriptome generator. Rather than imposing mechanistic dynamics on the full transcriptome, MeCoGen leverages biological priors where available and learns the remaining variation from data.
To accommodate the hurdle-like structure of single-cell expression, the generator separately models gene occurrence and positive-expression magnitude.

Formally, let
\(
\mathcal D_{\leq t_n}
=
\{(t_k,\mathcal Y_{t_k})\}_{t_k\leq t_n}
\)
denote observed temporal snapshots, where
\(
\mathcal Y_{t_k}
=
\{\vy_i(t_k)\}_{i=1}^{N_k}
\)
is the gene-expression population of size $N_k$ observed at time $t_k$.
Our goal is to forecast the distribution of a future cell state
$\vy_t$ at $t>t_n$, optionally conditioned on known experimental inputs $\vu$.
We partition gene expression as
$\vy_t=(\vx_t,\vr_t)$, where
$\vx_t\in\mathbb R_+^{G_x}$ contains mechanistically modeled core genes and
$\vr_t\in\mathbb R_+^{G_r}$ contains the remaining genes, with $G=G_\vx+G_\vr$. Let
$s_t\in\{1,\ldots,K_s\}$ denote the developmental state of the cell.
Together, $\vx_t$ and $s_t$ define the structured mechanistic state
$\vz_t=(\vx_t,s_t)$.
MeCoGen models the future population distribution as
\begin{equation}
    p(\vy_t\mid\mathcal D_{\leq t_n},\vu)
    =
    \sum_{s=1}^{K_s}
    p_{\mathcal M}
    (\vx_t,s_t=s\mid\mathcal D_{\leq t_n},\vu)\,
    p_\phi(\vr_t\mid\vx_t,s_t=s),
    \qquad t>t_n.
    \label{eq:hybrid_factorization}
\end{equation}
where the mechanistic component $p_{\mathcal M}$ extrapolates the future
distribution of core-gene expression and developmental state, and the conditional
generator $p_\phi$ generates the remaining transcriptome conditioned on this
structured state. This factorization assumes that temporal and experimental
effects on $\vr_t$ are mediated through the structured state
$\vz_t=(\vx_t,s_t)$.
Sections~\ref{sec:mechanism}, \ref{sec:generator}, and \ref{sec:transport}
describe the mechanistic extrapolation model, conditional transcriptome
generator, and training procedure, respectively.

\subsection{Mechanistic Structured-State Extrapolation}
\label{sec:mechanism}

\paragraph{Core gene regulatory dynamics.}
For each biological system, a compact signed GRN is constructed using prior biological knowledge, which can be obtained from existing biological knowledge graphs, molecular interaction databases such as STRING, functional annotations such as Gene Ontology (GO), or curated scientific literature. In this study, we adopt a two-stage, AI-assisted literature curation procedure. Given the species, cell types, and developmental context, a construction agent first identifies core regulatory genes and retrieves experimentally investigated regulatory interactions. Each candidate interaction is recorded with its regulator, target, regulatory sign, supporting experimental findings, and bibliographic reference. A separate verification agent then examines the original sources to assess the reported evidence, regulatory direction and sign, and biological context, while identifying unsupported or conflicting claims. The resulting network is fixed before kinetic parameter calibration and evaluated independently of held-out forecasting targets. The construction and verification criteria are detailed in Appendix \ref{app:inference_grn}.
The resulting gene-regulatory network (GRN) encodes activating and repressive effects through Hill-type regulatory functions \citep{santillan2008use}.
For each simulated cell $i$, core-gene expression evolves according to stochastic production and degradation dynamics. For gene $g$,
\begin{equation}
    dP_{ig}
    =
    p_g(\vx_i(t),s_i(t),\vu_t)\,dt
    +
    \sqrt{
        \frac{2p_g(\vx_i(t),s_i(t),\vu_t)}{\beta_g}
    }\,
    dW_{ig}^{\mathrm{prod}}(t),
\end{equation}
and
\begin{equation}
    dD_{ig}
    =
    \gamma_g(s_i(t))x_{ig}(t)\,dt
    +
    \sqrt{\gamma_g(s_i(t))x_{ig}(t)}\,
    dW_{ig}^{\mathrm{deg}}(t),
\end{equation}
with independent Wiener processes, where $p_g(\vx_i(t),s_i(t),\vu_t)$ is the GRN-driven production rate of gene $g$, $\beta_g$ controls the production-associated bursting stochasticity
in the Chemical-Langevin regime, and $\gamma_g(s_i(t))$ is the developmental-state-dependent degradation rate. The production rate depends on regulatory inputs, developmental state, and optional experimental conditions.
The net core-gene dynamics are therefore
\begin{equation}
    dx_{ig}(t)=dP_{ig}-dD_{ig}.
    \label{eq:core_gene_sde}
\end{equation}
The noise term captures transcriptional stochasticity, with a compound-Poisson formulation used for low-copy genes (Appendix~\ref{app:mechanism_details}).

\paragraph{Developmental-state transitions.}
For each simulated cell $i$, the developmental state $s_i(t)$ evolves as a topology-constrained continuous-time Markov process on a curated, biologically supported developmental graph. For an admissible transition $(s,s')$, the transition rate is
\begin{equation}
q_{ss',i}(t)
=
q_{ss'}^{\max}
\Phi_{ss'}(\vx_i(t);k_{ss'})
\eta_{ss',i}
+
\beta_{ss'}t
+
\kappa_{ss'}u(t),
    \label{eq:state_hazard}
\end{equation}
where $\Phi_{ss'}(\vx_i(t);k_{ss'})\in[0,1]$ is a Hill-type regulatory
propensity determined by the transition-specific trigger-gene activity,
$\beta_{ss'}t$ captures edge-specific temporal progression, and
$\kappa_{ss'}$ captures sensitivity to experimental inputs
(see Appendix~\ref{app:mechanism_details}).
Developmental state modulates regulatory kinetics, whereas core-gene expression governs state transitions.

\paragraph{Population dynamics and structured-state prediction.}
To model differential expansion and depletion, each simulated trajectory is
assigned a time-varying population representation $w_i(t)$,
\begin{equation}
    \frac{d w_i(t)}{dt}
    =
    r_{s_i(t)}(t)\,w_i(t),
    \qquad
    w_i(0)=1,
    \label{eq:cell_weight}
\end{equation}
where $r_s(t)$ is the net growth rate of developmental state $s$. The normalized representations define the predicted future distribution
$p_{\mathcal M}(\vx_t,s_t\mid\mathcal D_{\le t_n},\vu)$, which provides the
future structured condition for transcriptome generation.
Dataset-specific choices of $r_s(t)$ and simulation details are provided in Appendix~\ref{app:mechanism_details}.

Before being used as the generator condition, the simulated core-gene profiles
are calibrated state by state (M3). For a cell assigned to state $z$, the
on/off status of each core gene is redrawn from that gene's training-day
on-rate in state $z$; a gene active both in the simulation and in the redraw
keeps its simulated level after a per-gene quantile correction, and a newly
activated gene takes a value drawn from the training-day positive expression of
that gene in state $z$. All calibration statistics are estimated on the
training days only. The calibration therefore corrects the marginals of the
simulated condition, whereas the state of each cell and the timing of its
transitions are those of the mechanistic model. Details are provided in
Appendix~\ref{app:mechanism_calibration}.

\subsection{Joint Stochastic Transcriptome Generation}
\label{sec:generator}

The generated expression block
$\vr_t\in\mathbb{R}_+^{G_r}$ is disjoint from the mechanistic core.
Because these genes exhibit both substantial sparsity and correlated positive expression, MeCoGen adopts a hurdle decomposition,
\begin{equation}
    \vr_t=\vb_t\odot\va_t,
    \qquad
    b_{t,g}=\mathbb I[r_{t,g}>0],
    \label{eq:hurdle}
\end{equation}
where $g\in\{1,\ldots,G_r\}$ indexes the conditionally generated genes, $\vb_t\in\{0,1\}^{G_r}$ denotes the multigene occurrence pattern, and
$\va_t\in\mathbb R_+^{G_r}$ the positive-expression magnitudes.

Conditioned on the structured state $\vz_t=(\vx_t,s_t)$, we factorize the
joint distribution as
\begin{equation}
    p_\phi(\vb_t,\va_t\mid\vz_t)
    =
    p_\theta(\vb_t\mid\vz_t)\,
    p_\psi(\va_t\mid\vb_t,\vz_t).
    \label{eq:hurdle_factorization}
\end{equation}
This factorization defines a hierarchical conditional generator for
$\vr_t$: first sampling the occurrence pattern
$\vb_t\sim p_\theta(\vb_t\mid\vz_t)$, and then sampling the corresponding
positive-expression magnitudes
$\va_t\sim p_\psi(\va_t\mid\vb_t,\vz_t)$.
The resulting pair $(\vb_t,\va_t)$ is mapped deterministically to the
expression vector through~\eqref{eq:hurdle}, thereby inducing the
conditional distribution $p_\phi(\vr_t\mid\vz_t)$.
Notably, the occurrence mask $\vb_t$ represents observed gene occurrence and
is distinct from the transcriptional bursting dynamics in the mechanistic
core.

\paragraph{Joint occurrence diffusion.}
To capture coordinated sparsity patterns, we model the occurrence mask jointly as $p_\theta(\vb_t\mid\vz_t)$ using conditional discrete diffusion.
The forward process progressively corrupts $\vb_t$ by replacing entries with unbiased Bernoulli samples,
\begin{equation}
    b_{t,g}^{(k)}
    =
    \begin{cases}
        b_{t,g}^{(0)}, & \text{with probability }\bar\alpha_k,\\
        \operatorname{Bernoulli}(1/2),
        & \text{with probability }1-\bar\alpha_k .
    \end{cases}
    \label{eq:occ_forward}
\end{equation}
where $\bar\alpha_k$ is the cumulative retention probability at diffusion
step $k$. A conditional denoiser predicts the clean occurrence probabilities
\(
\hat{\vp}_{0,\theta}^{(k)}
=
\vp_\theta(\vb_t^{(k)},k,\vz_t),
\)
and is trained with binary cross-entropy,
\begin{equation}
\mathcal L_{\mathrm{occ}}
=
\mathbb E_{\vb_t^{(0)},\vz_t,k}
\left[
\mathrm{BCE}
\left(
\hat{\vp}_{0,\theta}^{(k)},
\vb_t^{(0)}
\right)
\right].
\label{eq:occ_loss}
\end{equation}
Conditioning on the full corrupted mask enables the model to capture multigene occurrence dependencies. Additional details are provided in Appendix~\ref{app:generator}.

\paragraph{Conditional flow matching for positive magnitudes.}
Given an occurrence mask $\vb_t$, MeCoGen models positive-expression magnitudes $\va_t$ jointly using conditional flow matching.
Positive entries are log-transformed and standardized, $ \widetilde{\va}_t=\mathcal T_{+}(\va_t)$.
Given a Gaussian source sample $\boldsymbol{\epsilon}\sim\mathcal N(0,I)$, we define the OT-based linear interpolation
\begin{equation}
    \vh_\tau
    =
    (1-\tau)\boldsymbol{\epsilon}
    +
    \tau\widetilde{\va}_t,
    \qquad
    \tau\in[0,1].
\end{equation}
We train a conditional vector field by matching the target velocity 
$\widetilde{\va}_t-\boldsymbol{\epsilon}$, i.e.,
\begin{equation}
\mathcal L_{\mathrm{FM}}
=
\mathbb E
\left[
\frac{
\sum_g b_{t,g}
\left[
v_{\psi,g}(h_\tau,\tau;b_t,z_t)
-
(\tilde a_{t,g}-\epsilon_g)
\right]^2
}{
\max\left(1,\sum_g b_{t,g}\right)
}
\right].
\label{eq:flow_matching_loss}
\end{equation}
Only expressed genes contribute to the loss.
At generation time, we sample $\vh_0\sim\mathcal N(0,I)$ and integrate
\begin{equation}
    \frac{d\vh_\tau}{d\tau}
    =
    \vv_\psi(\vh_\tau,\tau;\vb_t,\vz_t),
    \qquad
    \tau\in[0,1],
    \label{eq:flow_ode}
\end{equation}
before mapping the endpoint back to the original expression scale,
$\va_t=\mathcal T_{+}^{-1}(\vh_1)$.
The generated transcriptome therefore follows the hierarchy 
\begin{equation}
    \vz_t
    \longrightarrow
    \vb_t\sim p_\theta(\vb_t\mid\vz_t)
    \longrightarrow
    \va_t\sim p_\psi(\va_t\mid\vb_t,\vz_t)
    \longrightarrow
    \vr_t=\vb_t\odot\va_t .
    \label{eq:hierarchical_generation}
\end{equation}

\subsection{Sequential Training and Optional Transport Regularization}
\label{sec:transport}

The occurrence and magnitude models are trained sequentially.
We first optimize the conditional occurrence diffusion,
\(
    \theta^\star
    =
    \arg\min_\theta
    \mathcal L_{\mathrm{occ}}(\theta),
\)
and freeze the resulting model before training the magnitude flow model.
The latter is optimized as
\begin{equation}
    \psi^\star
    =
    \arg\min_\psi
    \left[
        \mathcal L_{\mathrm{FM}}(\psi)
        +
        \lambda_{\mathrm{OT}}
        \mathcal L_{\mathrm{OT}}(\psi;\theta^\star)
    \right],
    \label{eq:magnitude_training}
\end{equation}
where the default MeCoGen model uses $\lambda_{\mathrm{OT}}=0$.
We additionally examine nonzero values of \(\lambda_{\mathrm{OT}}\) in an ablation study to assess the effect of transport regularization.

For the optional transport term, observed training-cell states
$z=(x,s)$ provide the condition; occurrence masks are sampled from the frozen
diffusion model $p_{\theta^\star}$, and positive-expression magnitudes are
generated by integrating the conditional flow.
Combining the generated expression block with its corresponding core expression
gives samples in the full modeled expression space $[\vx,\vr]$.
Let
$\widehat{\mu}_{[\vx,\vr]}$ and $\mu_{[\vx,\vr]}$
denote the generated and observed empirical distributions in this space,
respectively.
We define
\begin{equation}
    \mathcal L_{\mathrm{OT}}
    =
    \operatorname{Sinkhorn}_{p=2,\varepsilon}
    \left(
        \widehat{\mu}_{[\vx,\vr]},
        \mu_{[\vx,\vr]}
    \right),
    \label{eq:ot_loss}
\end{equation}
where $\mathrm{Sinkhorn}_{p=2,\varepsilon}$ denotes the
$p=2$ Sinkhorn discrepancy used for population-level
transport regularization.
Because the occurrence model is frozen, this auxiliary objective regularizes
the magnitude flow while preserving the learned occurrence model.
Implementation details of the Sinkhorn objective and differentiable flow
integration are provided in Appendix~\ref{app:transport_details}.

\section{Experiments and Results}
\label{sec:experiments_results}

\paragraph{Experimental setup and evaluation.}

We evaluate MeCoGen on three temporal single-cell datasets: human iPSC-to-cardiomyocyte differentiation (iPSC-CM) \citep{elorbany2022single}, mouse fibroblast reprogramming (WOT-MEF) \citep{schiebinger2019wot}, and human pancreatic endocrine differentiation (SC-islet) \citep{veres2019charting}. For iPSC-CM, training days 0, 1, 3, 5, and 7 are used to forecast days 11 and 15 with a 33-gene core and six-state branching topology. WOT-MEF uses 41 core genes and four rolling out-of-time splits; SC-islet uses 45 core genes, training days 0--5, and forecasts days 6--7. Each system includes 2{,}000 disjoint downstream genes, yielding 2{,}033--2{,}045 modeled genes. Developmental transitions and trigger genes are specified in Appendix~\ref{app:inference_grn} (Table~\ref{tab:ctmc_topologies}); signed GRNs, evidence annotations, and references appear in Tables~\ref{tab:grn_ipsc}--\ref{tab:grn_islet}. Temporal splits and state coverage, including underrepresented training states, are detailed in Appendix~\ref{app:data} (Table~\ref{tab:state_coverage}).

We compare with scNODE, scIMF, and LGP-OT, using their released implementations and restricting model selection to the training window (Appendix~\ref{app:baselines}). We evaluate population distributions using MMD, Energy distance, and Sinkhorn-$W_2$; gene-wise marginals using mean KS; and sparsity using mean per-gene zero-fraction error (Zero). To interpret raw transport distances, we also report $\Delta W_2^{\mathrm{full}}$, the mean absolute difference from a real-versus-real \emph{Real--Split} reference. This finite-sample reference is not a theoretical lower bound. Agreement with the Real--Split scale is treated as a diagnostic
rather than a standalone accuracy criterion. Our forecasting
conclusions rely on complementary evidence from MMD, Energy,
gene-wise KS, and zero-fraction error. Metric definitions and evaluation details are given in Appendix~\ref{app:metrics}.

\begin{table}[t]
\centering
\caption{
Out-of-time forecasting with 2{,}000 downstream genes.
Metrics use the full core-plus-downstream panel, averaged
over D11/D15 (iPSC-CM), D6/D7 (SC-islet), or four rolling
splits (WOT-MEF).
Mean $\pm$ SD across four training seeds, each averaging
three generation seeds.
MMD and SC-islet Energy are scaled by $10^3$.
}
\label{tab:main_results}
\small
\resizebox{\textwidth}{!}{
\begin{tabular}{llrrrrrr}
\hline
\textbf{Dataset} & \textbf{Method}
& $\mathbf{MMD}\mathbf{\times10^3}\downarrow$
& \textbf{Energy}$\downarrow$
& \textbf{KS}$\downarrow$
& \textbf{Zero}$\downarrow$
& $\mathbf{W_2^{\rm full}}$
& $\mathbf{\Delta W_2^{\rm full}}\downarrow$\\
\hline
iPSC-CM
& \textit{Real--Split}
& $0.13\pm0.01$ & $0.009\pm0.000$
& $0.010\pm0.000$ & $0.008\pm0.000$
& $23.37\pm0.02$ & --\\
& \textbf{MeCoGen}
& $\mathbf{6.07\pm0.61}$ & $\mathbf{0.258\pm0.025}$
& $\mathbf{0.114\pm0.007}$ & $\mathbf{0.049\pm0.013}$
& $24.68\pm0.23$ & $\mathbf{1.31\pm0.23}$\\
& scIMF
& $24.07\pm0.16$ & $2.328\pm0.015$
& $0.728\pm0.001$ & $0.710\pm0.001$
& $17.72\pm0.01$ & $5.65\pm0.01$\\
& scNODE
& $31.37\pm3.14$ & $2.589\pm0.097$
& $0.700\pm0.004$ & $0.678\pm0.004$
& $18.71\pm0.27$ & $4.65\pm0.27$\\
& LGP-OT
& $30.93\pm0.43$ & $2.851\pm0.064$
& $0.706\pm0.004$ & $0.682\pm0.005$
& $18.15\pm0.06$ & $5.22\pm0.06$\\
\hline
SC-islet
& \textit{Real--Split}
& $0.0001$ & $0.009$ & $0.014$ & $0.011$ & $26.09$ & --\\
& \textbf{MeCoGen}
& $\mathbf{0.0029\pm0.0002}$ & $\mathbf{0.160\pm0.010}$
& $\mathbf{0.176\pm0.003}$ & $\mathbf{0.063\pm0.003}$
& $28.06\pm0.04$ & $\mathbf{1.97\pm0.04}$\\
& scIMF
& $0.0069\pm0.0001$ & $0.746\pm0.014$
& $0.620\pm0.001$ & $0.616\pm0.001$
& $19.39\pm0.02$ & $6.70\pm0.02$\\
& scNODE
& $0.0071\pm0.0009$ & $0.748\pm0.062$
& $0.612\pm0.003$ & $0.609\pm0.003$
& $20.03\pm0.22$ & $6.05\pm0.22$\\
& LGP-OT
& $0.0101\pm0.0003$ & $1.091\pm0.022$
& $0.603\pm0.001$ & $0.591\pm0.002$
& $19.94\pm0.05$ & $6.15\pm0.05$\\
\hline
WOT-MEF
& \textit{Real--Split}
& $0.0002$ & $0.156$ & $0.033$ & $0.017$ & $18.90$ & --\\
& \textbf{MeCoGen}
& $\mathbf{0.0083\pm0.0002}$ & $\mathbf{3.626\pm0.064}$
& $\mathbf{0.168\pm0.003}$ & $\mathbf{0.110\pm0.005}$
& $20.76\pm0.06$ & $\mathbf{1.86\pm0.06}$\\
& scIMF
& $0.0215\pm0.0001$ & $15.918\pm0.117$
& $0.563\pm0.001$ & $0.487\pm0.000$
& $15.34\pm0.01$ & $3.57\pm0.01$\\
& scNODE
& $0.0343\pm0.0003$ & $20.663\pm0.608$
& $0.536\pm0.008$ & $0.422\pm0.006$
& $16.67\pm0.09$ & $2.23\pm0.09$\\
& LGP-OT
& $0.0336\pm0.0025$ & $19.569\pm1.157$
& $0.511\pm0.009$ & $0.396\pm0.014$
& $16.74\pm0.18$ & $3.13\pm0.14$\\
\hline
\end{tabular}}
\end{table}

\begin{figure*}[t]
\centering
\includegraphics[width=\textwidth]{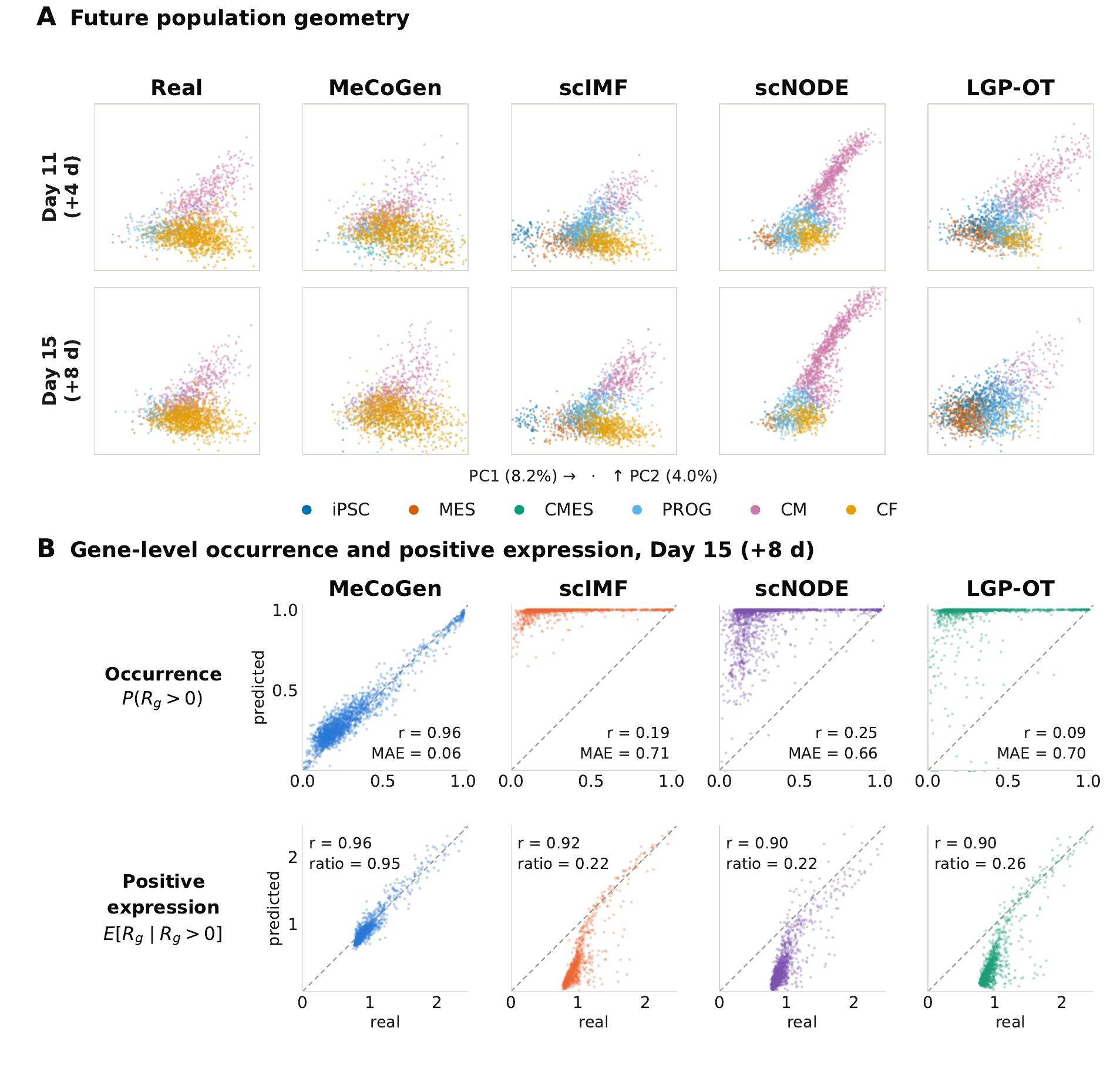}
\caption{
iPSC-CM forecasts with 2{,}000 downstream genes.
(A) D11/D15 populations in a shared PCA basis fitted on training-day
cells using the core genes and the 200 most highly variable downstream
genes (12.2\% explained variance; all metrics use the full gene panel),
colored by state; baseline states use a training-fitted classifier.
All panels share the same axes (at most 1.1\% of cells fall outside).
(B) D15 predicted versus real per-gene occurrence
$P(R_g>0)$ and mean positive expression
$E[R_g\mid R_g>0]$ (at least 20 positive cells in both populations).
Dashed lines: equality; $r$: Pearson correlation;
MAE: mean absolute error; ratio: median per-gene predicted-to-real
ratio of positive expression.
}
\label{fig:main_results}
\end{figure*}

\paragraph{Forecasting accuracy and structural fidelity.}
With 2{,}000 downstream genes, MeCoGen achieves the lowest
MMD, Energy, KS, and Zero across all three systems
(Table~\ref{tab:main_results}).
MMD improves by approximately $75\%$, $58\%$, and $61\%$
over the strongest baseline on iPSC-CM, SC-islet, and WOT-MEF,
respectively.
Figure~\ref{fig:main_results} shows improved developmental-state
organization and expression fidelity: at D15, occurrence
correlation is $0.96$ versus $0.09$--$0.25$, occurrence MAE
is $0.06$ versus $0.66$--$0.71$, and the median
positive-expression ratio is $0.95$ versus $0.22$--$0.26$.

\paragraph{Isolating mechanistic future conditioning.}
Table~\ref{tab:conditioning} fixes the downstream generator
and compares mechanistic conditions with scNODE predictions
using the same core-gene panel and states assigned by a
training-fitted classifier.
Both predictors receive the same M3 calibration procedure,
fitted only using training-window data.
This controls for calibration and generator differences,
isolating the contribution of mechanistic future conditioning.
Calibrated full-panel MMD is similar at $+4$\,d
($7.52$ versus $7.95$), but separates at $+8$\,d
($7.01$ versus $22.96$), with Energy $0.296$ versus $0.983$
and State TV $0.094$ versus $0.528$.
Thus, the mechanistic advantage becomes more pronounced
at longer forecasting horizons.

\begin{table}[t]
\centering
\caption{
Fixed-generator conditioning on iPSC-CM
(2{,}000 downstream genes).
State TV compares state proportions; $c$ and $\mathrm{full}$
denote core and full-panel metrics.
Mean $\pm$ SD over six Stage-1 fits $\times$ three generation
seeds (oracle: three generation seeds); MMD is scaled by $10^3$.
}
\label{tab:conditioning}
\small
\resizebox{\textwidth}{!}{
\begin{tabular}{llrrrrr}
\hline
\textbf{Horizon} & \textbf{Condition}
& \textbf{State TV}$\downarrow$
& $\mathbf{MMD_c}\downarrow$
& $\mathbf{Energy_c}\downarrow$
& $\mathbf{MMD^{full}}\downarrow$
& $\mathbf{Energy^{full}}\downarrow$\\
\hline
$+4$d
& Oracle
& $0.015\pm0.008$ & $0.0077\pm0.0015$
& $0.000053\pm0.000010$ & $2.88\pm0.03$ & $0.126\pm0.001$\\
& Mechanism, no M3
& $0.068\pm0.027$ & $4.20\pm0.07$
& $0.0267\pm0.0007$ & $13.49\pm0.50$ & $0.576\pm0.022$\\
& \textbf{Mechanism + M3 (MeCoGen)}
& $\mathbf{0.068\pm0.027}$ & $\mathbf{1.04\pm0.06}$
& $\mathbf{0.0047\pm0.0004}$
& $\mathbf{7.52\pm0.52}$ & $\mathbf{0.321\pm0.022}$\\
& Data-driven, no M3
& $0.460\pm0.037$ & $2.21\pm0.16$
& $0.0139\pm0.0013$ & $14.44\pm0.90$ & $0.621\pm0.039$\\
& Data-driven + M3
& $0.460\pm0.037$ & $1.25\pm0.10$
& $0.0074\pm0.0008$ & $7.95\pm0.63$ & $0.342\pm0.027$\\
\hline
$+8$d
& Oracle
& $0.008\pm0.002$ & $0.0045\pm0.0008$
& $0.000026\pm0.000003$ & $3.97\pm0.03$ & $0.172\pm0.001$\\
& Mechanism, no M3
& $0.094\pm0.029$ & $4.96\pm0.07$
& $0.0265\pm0.0009$ & $12.19\pm0.58$ & $0.515\pm0.025$\\
& \textbf{Mechanism + M3 (MeCoGen)}
& $\mathbf{0.094\pm0.029}$ & $\mathbf{1.59\pm0.08}$
& $\mathbf{0.0064\pm0.0003}$
& $\mathbf{7.01\pm0.39}$ & $\mathbf{0.296\pm0.017}$\\
& Data-driven, no M3
& $0.528\pm0.015$ & $5.99\pm0.36$
& $0.0467\pm0.0045$ & $37.29\pm1.71$ & $1.602\pm0.073$\\
& Data-driven + M3
& $0.528\pm0.015$ & $4.21\pm0.27$
& $0.0318\pm0.0036$ & $22.96\pm2.12$ & $0.983\pm0.091$\\
\hline
\end{tabular}}
\end{table}

The advantage also holds without M3
($+8$\,d MMD $12.19$ versus $37.29$).
M3 improves mechanistic core MMD from $4.96$ to $1.59$
without changing state proportions, distinguishing expression
calibration from developmental extrapolation.
Oracle conditioning uses the true future core expression
and state labels, further reducing full-panel MMD to
$2.88$/$3.97$.
This identifies remaining gains available from more accurate
conditions, alongside residual conditional-generation error.

\paragraph{Occurrence--magnitude factorization and joint modeling.}
Table~\ref{tab:generator_ablation} fixes the future condition.
Independent generates genes independently with separate
occurrence and positive-magnitude distributions;
Joint-Occ.\ adds joint occurrence diffusion;
MeCoGen additionally models magnitudes jointly through
conditional flow matching.
Direct FM and cVAE generate expression without this split.

\begin{table}[t]
\centering
\caption{
Generator and transport ablations with a fixed mechanistic
condition on iPSC-CM.
Metrics use the 2{,}000 downstream genes, averaged over D11/D15.
Mean $\pm$ SD over five generation seeds; MMD is scaled by $10^3$.
MeCoGen-OT rows specify $\lambda_{\rm OT}$.
}
\label{tab:generator_ablation}
\small
\resizebox{\textwidth}{!}{
\begin{tabular}{lrrrrrr}
\hline
\textbf{Variant}
& $\mathbf{MMD}\downarrow$
& \textbf{Energy}$\downarrow$
& \textbf{KS}$\downarrow$
& \textbf{Zero}$\downarrow$
& $\mathbf{W_2}$
& $\mathbf{\Delta W_2}\downarrow$\\
\hline
Independent
& $16.96\pm0.01$ & $0.721\pm0.000$ & $0.162\pm0.000$
& $0.0306\pm0.0001$ & $23.79\pm0.00$ & $0.54\pm0.00$\\
Joint-Occ.
& $5.98\pm0.04$ & $0.261\pm0.002$ & $0.214\pm0.001$
& $0.0667\pm0.0005$ & $23.79\pm0.01$ & $0.54\pm0.01$\\
\textbf{MeCoGen}
& $6.31\pm0.03$ & $0.267\pm0.001$
& {\boldmath$0.124\pm0.000$}
& $0.0667\pm0.0005$ & $24.59\pm0.01$ & $1.34\pm0.01$\\
\hline
Direct FM
& $6.14\pm0.03$ & $0.276\pm0.001$ & $0.440\pm0.000$
& $0.4327\pm0.0003$ & $22.40\pm0.01$ & $0.85\pm0.01$\\
cVAE
& $6.87\pm0.05$ & $0.312\pm0.002$ & $0.445\pm0.001$
& $0.4375\pm0.0013$ & $22.22\pm0.11$ & $1.03\pm0.11$\\
\hline
MeCoGen-OT ($10^{-3}$)
& $30.87\pm0.14$ & $1.769\pm0.009$ & $0.214\pm0.000$
& $0.0552\pm0.0005$ & $19.71\pm0.00$ & $3.54\pm0.00$\\
MeCoGen-OT ($10^{-2}$)
& $29.54\pm0.11$ & $1.673\pm0.007$ & $0.212\pm0.000$
& $0.0556\pm0.0005$ & $19.65\pm0.00$ & $3.60\pm0.00$\\
MeCoGen-OT ($10^{-1}$)
& $30.22\pm0.12$ & $1.730\pm0.007$ & $0.214\pm0.000$
& $0.0537\pm0.0004$ & $19.63\pm0.00$ & $3.63\pm0.00$\\
\hline
\end{tabular}}
\end{table}

Factorization is intended to improve sparse gene-wise
distributions.
Consistent with this expectation, Direct FM and cVAE have
comparable MMD/Energy but much worse KS
($0.440$/$0.445$ versus $0.124$) and Zero
($0.433$/$0.438$ versus $0.067$).
Joint occurrence reduces MMD from $16.96$ to $5.98$ and
Energy from $0.721$ to $0.261$; joint magnitudes then reduce
KS from $0.214$ to $0.124$ with similar MMD/Energy.
Independent has the lowest Zero but higher MMD and Energy.
These controls establish complementary contributions of
factorization and joint modeling.

\paragraph{Transport metrics can favor overly smooth forecasts.}
Raw Sinkhorn-$W_2$ can favor overly concentrated or smoothed
predictions.
Even random disjoint subsets of the same real iPSC-CM
population have $W_2=23.37$, whereas baselines obtain
$17.72$--$18.71$ despite substantially worse MMD, Energy,
KS, and Zero.
We therefore do not use raw $W_2$ to rank models, but retain
it for comparison with baseline reporting.
$\Delta W_2$ measures the mean absolute deviation from the
corresponding target-wise Real--Split reference.
This reference describes finite-sample variability, not a
lower bound; closeness alone does not establish accuracy.

The OT sweep reinforces this concern: nonzero regularization
lowers $W_2$ from $24.59$ to $19.63$--$19.71$ but worsens
MMD from $6.31$ to $29.54$--$30.87$ and Energy from $0.267$
to $1.673$--$1.769$, while increasing $\Delta W_2$.
We consequently use $\lambda_{\rm OT}=0$ and assess accuracy
through the four complementary metrics above.

\paragraph{Regulatory and developmental dynamics.}
Table~\ref{tab:mechanism_ablation} holds the generator fixed
while perturbing GRN regulation or state-transition gating,
the dependence of developmental transition rates on
trigger-gene expression
(Appendix~\ref{app:state_transition_para}).
Removing regulation eliminates regulator and state dependence
from gene production.
Constant-rate Markov transitions retain the same developmental
topology; linear extrapolation of state fractions provides
another simpler control.

\begin{table}[t]
\centering
\caption{
Mechanistic ablations on iPSC-CM with the same downstream
generator (2{,}000 downstream genes).
Percentage changes relative to the full mechanism;
mean $\pm$ SD over Stage-1 fits $\times$ generation seeds.
}
\label{tab:mechanism_ablation}
\small
\begin{tabular}{lrrrr}
\hline
& \multicolumn{2}{c}{$\mathbf{\Delta}$\textbf{MMD}$\downarrow$}
& \multicolumn{2}{c}{$\mathbf{\Delta}$\textbf{Energy}$\downarrow$}\\
\textbf{Stage-1 specification}
& $+4$d & $+8$d & $+4$d & $+8$d\\
\hline
\textbf{Full mechanism}
& $0\%$ & $0\%$ & $0\%$ & $0\%$\\
\hline
Regulation removed
& $+31\pm2\%$ & $+40\pm5\%$
& $+30\pm2\%$ & $+40\pm4\%$\\
Random GRN wiring
& $+15\pm4\%$ & $+6\pm2\%$
& $+14\pm4\%$ & $+6\pm2\%$\\
Random state gating
& $+76\pm13\%$ & $+96\pm16\%$
& $+74\pm12\%$ & $+95\pm16\%$\\
Random GRN + random gating
& $+72\pm10\%$ & $+94\pm15\%$
& $+71\pm10\%$ & $+93\pm15\%$\\
\hline
Constant-rate Markov chain
& $+31\pm3\%$ & $+12\pm2\%$
& $+30\pm3\%$ & $+12\pm2\%$\\
Linear state fractions
& $+61\pm4\%$ & $+41\pm2\%$
& $+60\pm4\%$ & $+41\pm2\%$\\
\hline
\end{tabular}
\end{table}

At $+8$\,d, removing regulation, randomizing GRNs, and
randomizing gates increase MMD by $40\%$, $6\%$, and $96\%$,
respectively.
Constant-rate Markov and linear-fraction controls increase
it by $12\%$ and $41\%$; Energy follows the same pattern.
These results support regulated dynamics beyond the
developmental graph alone, with the larger effect of
randomizing transition gates highlighting the importance
of coupling gene expression to developmental progression.

\paragraph{Robustness and scaling.}
The advantage persists across all four WOT-MEF splits
(Appendix~\ref{app:wot_per_split},
Table~\ref{tab:wot_per_split}) and SC-islet
leave-one-timepoint-out tests, including interpolation at
D2--D6 and extrapolation at D7
(Appendix~\ref{app:loto}, Table~\ref{tab:loto}).
Calibrating baseline zero fractions to either training or
oracle target values improves KS, but even oracle-calibrated
baselines retain $4.8$--$5.9\times$ larger MMD and
$7.1$--$8.7\times$ larger Energy.
Positive-only KS remains $0.904$--$0.915$ versus $0.364$,
demonstrating that the gap extends beyond missing zeros
(Appendix~\ref{app:sparsity_control},
Table~\ref{tab:sparsity_control}).

MeCoGen also achieves the lowest KS across expression,
sparsity, and temporal-change groups, including highly
expressed/low-sparsity genes (approximately $0.16$ versus
$0.54$) and the remaining 1{,}800 genes outside the top-ranked
200 (Appendix~\ref{app:pergene}, Table~\ref{tab:pergene}).
Increasing the downstream panel tenfold raises Stage-2
training time only $1.8\times$ ($68$ to $122$\,s under
identical schedules); Stage~1 is unaffected by downstream
dimension (Appendix~\ref{app:optimization}).

\section{Conclusions and Discussion}
\label{sec:discussion}


We introduced MeCoGen, a hybrid framework that combines mechanistic state extrapolation with conditional transcriptome generation for out-of-time single-cell forecasting. Across three temporal single-cell systems, MeCoGen consistently outperforms data-driven baselines, demonstrating the value of mechanistically grounded future conditioning. Controlled experiments show that this advantage becomes more pronounced at longer forecasting horizons, while mechanistic ablations support the contributions of biologically supported regulatory interactions and state-dependent developmental transitions. Generator ablations further reveal the complementary contributions of joint occurrence and positive-expression magnitude modeling to distributional and gene-wise fidelity. Although the current framework relies on compact regulatory networks and prior biological knowledge, its application across distinct developmental systems demonstrates the flexibility of combining mechanistic extrapolation with data-driven generation. Overall, our results support a general strategy for single-cell forecasting: use biological mechanisms to extrapolate future states and flexible generative models to capture unresolved high-dimensional transcriptomic variation.

\section*{Funding Statement}
This work was supported by NIST (70NANB24H293, 70NANB17H002, and 70NANB21H086) and NSF (CMMI-2442970).

\section*{AI Use Statement}

Generative AI tools were used to assist with manuscript editing, language
refinement, organization of scientific writing, and literature search and
cross-checking. They were also used to assist with code development and
debugging for selected analyses and visualizations.
All AI-assisted text, references, code, analyses, and scientific claims were
reviewed and verified by the authors against the underlying literature,
implementations, data, and experimental results.
Generative AI was not used to autonomously conduct experiments, determine the
reported results, or make final scientific conclusions.
The authors take full responsibility for the content of the manuscript,
including all text, claims, analyses, and artifacts produced with the assistance
of generative AI.

\section*{Ethics Statement}

This work develops computational methods using previously published
single-cell transcriptomic datasets.
No new human or animal subjects were recruited and no new biological samples
were collected as part of this study.
The original studies are cited in the manuscript, and ethical oversight and
sample collection procedures are described in those publications.
The proposed method is intended for computational research and hypothesis
generation rather than clinical or diagnostic use.

\section*{Reproducibility Statement}

To support reproducibility, we provide:
\textbf{(1) Data and preprocessing:}
all three temporal single-cell datasets are publicly available, with
preprocessing, gene selection, and temporal train--test splits documented in
the appendix;
\textbf{(2) Model specification and training:}
the complete formulation of MeCoGen is provided in
Section~\ref{sec:method}, with dataset-specific mechanistic specifications,
generator architectures, training procedures, optimization hyperparameters,
and transport-regularization settings provided in the appendix;
\textbf{(3) Baselines and evaluation:}
we document baseline implementations and configurations, evaluation metrics,
temporal protocols, generation seeds, and uncertainty calculations, with all
fitting and calibration restricted to the corresponding training window; and
\textbf{(4) Code:}
code for preprocessing, model training, forecasting, and evaluation will be
made publicly available after the review process.

\bibliography{iclr2027_conference}

@article{elorbany2022single,
  title={Single-cell sequencing reveals lineage-specific dynamic genetic regulation of gene expression during human cardiomyocyte differentiation},
  author={Elorbany, Reem and Popp, Joshua M. and Rhodes, Katherine and Strober, Benjamin J. and Barr, Kenneth and Qi, Guanghao and Gilad, Yoav and Battle, Alexis},
  journal={PLoS Genetics},
  volume={18},
  number={1},
  pages={e1009666},
  year={2022},
  doi={10.1371/journal.pgen.1009666}
}

@article{veres2019charting,
  title={Charting cellular identity during human in vitro beta-cell differentiation},
  author={Veres, Adrian and Faust, Aubrey L. and Bushnell, Henry L. and Engquist, Elise N. and Kenty, Jennifer Hyoje-Ryu and Harb, George and Poh, Yeh-Chuin and Sintov, Elad and G{\"u}rtler, Mads and Pagliuca, Felicia W. and Peterson, Quinn P. and Melton, Douglas A.},
  journal={Nature},
  volume={569},
  number={7756},
  pages={368--373},
  year={2019},
  doi={10.1038/s41586-019-1168-5}
}

@article{jiang2026scimf,
  title={Learning collective multicellular dynamics with an interacting mean field neural SDE model},
  author={Jiang, Qi and Li, Longquan and Zhang, Lei and Wan, Lin},
  journal={PLoS Computational Biology},
  volume={22},
  number={1},
  pages={e1013916},
  year={2026},
  doi={10.1371/journal.pcbi.1013916}
}

@inproceedings{balik2026modeling,
  title={Modeling Temporal scRNA-seq Data with Latent Gaussian Process and Optimal Transport},
  author={Balik, Mehmet Yigit and L{\"a}hdesm{\"a}ki, Harri},
  booktitle={Proceedings of the 43rd International Conference on Machine Learning},
  year={2026},
  url={https://openreview.net/forum?id=8RE5i7g4uB}
}

@article{vinyard2025scdiffeq,
  title   = {Learning cell dynamics with neural differential equations},
  author  = {Vinyard, Michael E. and Rasmussen, Anders W. and Li, Ruitong and Klein, Allon M. and Getz, Gad and Pinello, Luca},
  journal = {Nature Machine Intelligence},
  volume  = {7},
  pages   = {1969--1984},
  year    = {2025},
  doi     = {10.1038/s42256-025-01150-3},
  url     = {https://doi.org/10.1038/s42256-025-01150-3}
}

@article{weinreb2018fundamental,
  title   = {Fundamental limits on dynamic inference from single-cell snapshots},
  author  = {Weinreb, Caleb and Wolock, Samuel and Tusi, Betsabeh K. and Socolovsky, Merav and Klein, Allon M.},
  journal = {Proceedings of the National Academy of Sciences},
  volume  = {115},
  number  = {10},
  pages   = {E2467--E2476},
  year    = {2018},
  doi     = {10.1073/pnas.1714723115},
  url     = {https://doi.org/10.1073/pnas.1714723115}
}

@article{schiebinger2019wot,
  title   = {Optimal-Transport Analysis of Single-Cell Gene Expression Identifies Developmental Trajectories in Reprogramming},
  author  = {Schiebinger, Geoffrey and Shu, Jian and Tabaka, Marcin and Cleary, Brian and Subramanian, Vidya and Solomon, Aryeh and Gould, Joshua and Liu, Siyan and Lin, Stacie and Berube, Peter and Lee, Lia and Chen, Jenny and Brumbaugh, Justin and Rigollet, Philippe and Hochedlinger, Konrad and Jaenisch, Rudolf and Regev, Aviv and Lander, Eric S.},
  journal = {Cell},
  volume  = {176},
  number  = {4},
  pages   = {928--943.e22},
  year    = {2019},
  doi     = {10.1016/j.cell.2019.01.006},
  url     = {https://doi.org/10.1016/j.cell.2019.01.006}
}

@inproceedings{tong2020trajectorynet,
  title     = {{TrajectoryNet}: A Dynamic Optimal Transport Network for Modeling Cellular Dynamics},
  author    = {Tong, Alexander and Huang, Jessie and Wolf, Guy and Van Dijk, David and Krishnaswamy, Smita},
  booktitle = {Proceedings of the 37th International Conference on Machine Learning},
  series    = {Proceedings of Machine Learning Research},
  volume    = {119},
  pages     = {9526--9536},
  year      = {2020},
  publisher = {PMLR},
  url       = {https://proceedings.mlr.press/v119/tong20a.html}
}

@inproceedings{huguet2022mioflow,
  title     = {Manifold Interpolating Optimal-Transport Flows for Trajectory Inference},
  author    = {Huguet, Guillaume and Magruder, Daniel Sumner and Tong, Alexander and Fasina, Oluwadamilola and Kuchroo, Manik and Wolf, Guy and Krishnaswamy, Smita},
  booktitle = {Advances in Neural Information Processing Systems},
  volume    = {35},
  pages     = {29705--29718},
  year      = {2022},
  doi       = {10.52202/068431-2154},
  url       = {https://proceedings.neurips.cc/paper_files/paper/2022/hash/bfc03f077688d8885c0a9389d77616d0-Abstract-Conference.html}
}

@article{yeo2021prescient,
  title   = {Generative modeling of single-cell time series with {PRESCIENT} enables prediction of cell trajectories with interventions},
  author  = {Yeo, Grace Hui Ting and Saksena, Sachit D. and Gifford, David K.},
  journal = {Nature Communications},
  volume  = {12},
  pages   = {3222},
  year    = {2021},
  doi     = {10.1038/s41467-021-23518-w},
  url     = {https://doi.org/10.1038/s41467-021-23518-w}
}

@article{zhang2024scnode,
  title   = {{scNODE}: generative model for temporal single cell transcriptomic data prediction},
  author  = {Zhang, Jiaqi and Larschan, Erica and Bigness, Jeremy and Singh, Ritambhara},
  journal = {Bioinformatics},
  volume  = {40},
  number  = {Supplement\_2},
  pages   = {ii146--ii154},
  year    = {2024},
  doi     = {10.1093/bioinformatics/btae393},
  url     = {https://doi.org/10.1093/bioinformatics/btae393}
}

@article{jiang2024pisde,
  title   = {A physics-informed neural {SDE} network for learning cellular dynamics from time-series {scRNA-seq} data},
  author  = {Jiang, Qi and Wan, Lin},
  journal = {Bioinformatics},
  volume  = {40},
  number  = {Supplement\_2},
  pages   = {ii120--ii127},
  year    = {2024},
  doi     = {10.1093/bioinformatics/btae400},
  url     = {https://doi.org/10.1093/bioinformatics/btae400}
}

@inproceedings{tong2024sf2m,
  title     = {Simulation-Free {Schr{\"o}dinger} Bridges via Score and Flow Matching},
  author    = {Tong, Alexander Y. and Malkin, Nikolay and Fatras, Kilian and Atanackovic, Lazar and Zhang, Yanlei and Huguet, Guillaume and Wolf, Guy and Bengio, Yoshua},
  booktitle = {Proceedings of the 27th International Conference on Artificial Intelligence and Statistics},
  series    = {Proceedings of Machine Learning Research},
  volume    = {238},
  pages     = {1279--1287},
  year      = {2024},
  publisher = {PMLR},
  url       = {https://proceedings.mlr.press/v238/tong24a.html}
}

@article{bintayyash2021gpcounts,
  title   = {Non-parametric modelling of temporal and spatial counts data from {RNA-seq} experiments},
  author  = {BinTayyash, Nuha and Georgaka, Sokratia and John, S. T. and Ahmed, Sumon and Boukouvalas, Alexis and Hensman, James and Rattray, Magnus},
  journal = {Bioinformatics},
  volume  = {37},
  number  = {21},
  pages   = {3788--3795},
  year    = {2021},
  doi     = {10.1093/bioinformatics/btab486},
  url     = {https://doi.org/10.1093/bioinformatics/btab486}
}

@article{woicik2023sagittarius,
  title   = {Extrapolating heterogeneous time-series gene expression data using {Sagittarius}},
  author  = {Woicik, Addie and Zhang, Mingxin and Chan, Janelle and Ma, Jianzhu and Wang, Sheng},
  journal = {Nature Machine Intelligence},
  volume  = {5},
  pages   = {699--713},
  year    = {2023},
  doi     = {10.1038/s42256-023-00679-5},
  url     = {https://doi.org/10.1038/s42256-023-00679-5}
}

@article{luo2024scdiffusion,
  title   = {{scDiffusion}: conditional generation of high-quality single-cell data using diffusion model},
  author  = {Luo, Erpai and Hao, Minsheng and Wei, Lei and Zhang, Xuegong},
  journal = {Bioinformatics},
  volume  = {40},
  number  = {9},
  pages   = {btae518},
  year    = {2024},
  doi     = {10.1093/bioinformatics/btae518},
  url     = {https://doi.org/10.1093/bioinformatics/btae518}
}

@article{herbach2017mechanistic,
  title   = {Inferring gene regulatory networks from single-cell data: a mechanistic approach},
  author  = {Herbach, Ulysse and Bonnaffoux, Arnaud and Espinasse, Thibault and Gandrillon, Olivier},
  journal = {BMC Systems Biology},
  volume  = {11},
  pages   = {105},
  year    = {2017},
  doi     = {10.1186/s12918-017-0487-0},
  url     = {https://doi.org/10.1186/s12918-017-0487-0}
}

@article{ventre2021cardamom,
  title   = {Reverse engineering of a mechanistic model of gene expression using metastability and temporal dynamics},
  author  = {Ventre, Elias},
  journal = {In Silico Biology},
  volume  = {14},
  pages   = {89--113},
  year    = {2021},
  doi     = {10.3233/ISB-210226},
  url     = {https://doi.org/10.3233/ISB-210226}
}

@article{ventre2023one,
  title   = {One model fits all: Combining inference and simulation of gene regulatory networks},
  author  = {Ventre, Elias and Herbach, Ulysse and Espinasse, Thibault and Benoit, G{\'e}rard and Gandrillon, Olivier},
  journal = {PLOS Computational Biology},
  volume  = {19},
  number  = {3},
  pages   = {e1010962},
  year    = {2023},
  doi     = {10.1371/journal.pcbi.1010962},
  url     = {https://doi.org/10.1371/journal.pcbi.1010962}
}

@article{dibaeinia2020sergio,
  title   = {{SERGIO}: A Single-Cell Expression Simulator Guided by Gene Regulatory Networks},
  author  = {Dibaeinia, Payam and Sinha, Saurabh},
  journal = {Cell Systems},
  volume  = {11},
  number  = {3},
  pages   = {252--271.e11},
  year    = {2020},
  doi     = {10.1016/j.cels.2020.08.003},
  url     = {https://doi.org/10.1016/j.cels.2020.08.003}
}

@article{cannoodt2021dyngen,
  title   = {Spearheading future omics analyses using {dyngen}, a multi-modal simulator of single cells},
  author  = {Cannoodt, Robrecht and Saelens, Wouter and Deconinck, Louise and Saeys, Yvan},
  journal = {Nature Communications},
  volume  = {12},
  pages   = {3942},
  year    = {2021},
  doi     = {10.1038/s41467-021-24152-2},
  url     = {https://doi.org/10.1038/s41467-021-24152-2}
}

@article{fortelny2020kpnn,
  title   = {Knowledge-primed neural networks enable biologically interpretable deep learning on single-cell sequencing data},
  author  = {Fortelny, Nikolaus and Bock, Christoph},
  journal = {Genome Biology},
  volume  = {21},
  pages   = {190},
  year    = {2020},
  doi     = {10.1186/s13059-020-02100-5},
  url     = {https://doi.org/10.1186/s13059-020-02100-5}
}

@article{roohani2024gears,
  title   = {Predicting transcriptional outcomes of novel multigene perturbations with {GEARS}},
  author  = {Roohani, Yusuf and Huang, Kexin and Leskovec, Jure},
  journal = {Nature Biotechnology},
  volume  = {42},
  pages   = {927--935},
  year    = {2024},
  doi     = {10.1038/s41587-023-01905-6},
  url     = {https://doi.org/10.1038/s41587-023-01905-6}
}

@article{lopez2018scvi,
  title   = {Deep generative modeling for single-cell transcriptomics},
  author  = {Lopez, Romain and Regier, Jeffrey and Cole, Michael B. and Jordan, Michael I. and Yosef, Nir},
  journal = {Nature Methods},
  volume  = {15},
  pages   = {1053--1058},
  year    = {2018},
  doi     = {10.1038/s41592-018-0229-2},
  url     = {https://doi.org/10.1038/s41592-018-0229-2}
}

@inproceedings{palma2025cfgen,
  title     = {Multi-Modal and Multi-Attribute Generation of Single Cells with {CFGen}},
  author    = {Palma, Alessandro and Richter, Till and Zhang, Hanyi and Lubetzki, Manuel and Tong, Alexander and Dittadi, Andrea and Theis, Fabian},
  booktitle = {International Conference on Learning Representations},
  year      = {2025},
  url       = {https://proceedings.iclr.cc/paper_files/paper/2025/hash/13079a5dd5c994a7e5f0cc691e0338e8-Abstract-Conference.html}
}

@article{sun2021scdesign2,
  title   = {{scDesign2}: a transparent simulator that generates high-fidelity single-cell gene expression count data with gene correlations captured},
  author  = {Sun, Tianyi and Song, Dongyuan and Li, Wei Vivian and Li, Jingyi Jessica},
  journal = {Genome Biology},
  volume  = {22},
  pages   = {163},
  year    = {2021},
  doi     = {10.1186/s13059-021-02367-2},
  url     = {https://doi.org/10.1186/s13059-021-02367-2}
}

@article{song2024scdesign3,
  title   = {{scDesign3} generates realistic in silico data for multimodal single-cell and spatial omics},
  author  = {Song, Dongyuan and Wang, Qingyang and Yan, Guanao and Liu, Tianyang and Sun, Tianyi and Li, Jingyi Jessica},
  journal = {Nature Biotechnology},
  volume  = {42},
  pages   = {247--252},
  year    = {2024},
  doi     = {10.1038/s41587-023-01772-1},
  url     = {https://doi.org/10.1038/s41587-023-01772-1}
}

@article{trapnell2014monocle,
  title   = {The dynamics and regulators of cell fate decisions are revealed by pseudotemporal ordering of single cells},
  author  = {Trapnell, Cole and Cacchiarelli, Davide and Grimsby, Jonna and Pokharel, Prapti and Li, Shuqiang and Morse, Michael and Lennon, Niall J. and Livak, Kenneth J. and Mikkelsen, Tarjei S. and Rinn, John L.},
  journal = {Nature Biotechnology},
  volume  = {32},
  pages   = {381--386},
  year    = {2014},
  doi     = {10.1038/nbt.2859},
  url     = {https://doi.org/10.1038/nbt.2859}
}

@article{qiu2017monocle2,
  title   = {Reversed graph embedding resolves complex single-cell trajectories},
  author  = {Qiu, Xiaojie and Mao, Qi and Tang, Ying and Wang, Li and Chawla, Raghav and Pliner, Hannah A. and Trapnell, Cole},
  journal = {Nature Methods},
  volume  = {14},
  pages   = {979--982},
  year    = {2017},
  doi     = {10.1038/nmeth.4402},
  url     = {https://doi.org/10.1038/nmeth.4402}
}

@article{haghverdi2016dpt,
  title   = {Diffusion pseudotime robustly reconstructs lineage branching},
  author  = {Haghverdi, Laleh and B{\"u}ttner, Maren and Wolf, F. Alexander and Buettner, Florian and Theis, Fabian J.},
  journal = {Nature Methods},
  volume  = {13},
  pages   = {845--848},
  year    = {2016},
  doi     = {10.1038/nmeth.3971},
  url     = {https://doi.org/10.1038/nmeth.3971}
}

@article{street2018slingshot,
  title   = {Slingshot: cell lineage and pseudotime inference for single-cell transcriptomics},
  author  = {Street, Kelly and Risso, Davide and Fletcher, Russell B. and Das, Diya and Ngai, John and Yosef, Nir and Purdom, Elizabeth and Dudoit, Sandrine},
  journal = {BMC Genomics},
  volume  = {19},
  pages   = {477},
  year    = {2018},
  doi     = {10.1186/s12864-018-4772-0},
  url     = {https://doi.org/10.1186/s12864-018-4772-0}
}

@article{setty2019palantir,
  title   = {Characterization of cell fate probabilities in single-cell data with {Palantir}},
  author  = {Setty, Manu and Kiseliovas, Vaidotas and Levine, Jacob and Gayoso, Adam and Mazutis, Linas and Pe'er, Dana},
  journal = {Nature Biotechnology},
  volume  = {37},
  pages   = {451--460},
  year    = {2019},
  doi     = {10.1038/s41587-019-0068-4},
  url     = {https://doi.org/10.1038/s41587-019-0068-4}
}

@article{wolf2019paga,
  title   = {{PAGA}: graph abstraction reconciles clustering with trajectory inference through a topology preserving map of single cells},
  author  = {Wolf, F. Alexander and Hamey, Philipp and Plass, Mireya and Solana, Jordi and Dahlin, Joakim S. and G{\"o}ttgens, Berthold and Rajewsky, Nikolaus and Simon, Lukas and Theis, Fabian J.},
  journal = {Genome Biology},
  volume  = {20},
  pages   = {59},
  year    = {2019},
  doi     = {10.1186/s13059-019-1663-x},
  url     = {https://doi.org/10.1186/s13059-019-1663-x}
}

@article{saelens2019comparison,
  title   = {A comparison of single-cell trajectory inference methods},
  author  = {Saelens, Wouter and Cannoodt, Robrecht and Todorov, Helena and Saeys, Yvan},
  journal = {Nature Biotechnology},
  volume  = {37},
  pages   = {547--554},
  year    = {2019},
  doi     = {10.1038/s41587-019-0071-9},
  url     = {https://doi.org/10.1038/s41587-019-0071-9}
}

@article{lamanno2018velocity,
  title   = {{RNA} velocity of single cells},
  author  = {La Manno, Gioele and Soldatov, Ruslan and Zeisel, Amit and Braun, Emelie and Hochgerner, Hannah and Petukhov, Viktor and Lidschreiber, Katja and Kastriti, Maria E. and L{\"o}nnerberg, Peter and Furlan, Alessandro and others},
  journal = {Nature},
  volume  = {560},
  pages   = {494--498},
  year    = {2018},
  doi     = {10.1038/s41586-018-0414-6},
  url     = {https://doi.org/10.1038/s41586-018-0414-6}
}

@article{bergen2020scvelo,
  title   = {Generalizing {RNA} velocity to transient cell states through dynamical modeling},
  author  = {Bergen, Volker and Lange, Marius and Peidli, Stefan and Wolf, F. Alexander and Theis, Fabian J.},
  journal = {Nature Biotechnology},
  volume  = {38},
  pages   = {1408--1414},
  year    = {2020},
  doi     = {10.1038/s41587-020-0591-3},
  url     = {https://doi.org/10.1038/s41587-020-0591-3}
}

@article{qiu2022dynamo,
  title   = {Mapping transcriptomic vector fields of single cells},
  author  = {Qiu, Xiaojie and Zhang, Yan and Martin-Rufino, James D. and Weng, Chen and Hosseinzadeh, S{\'e}bastien and Yang, Dian and Pogson, Ania N. and Hein, Marco Y. and Hoi Joseph Min, K. and Wang, Lijia and others},
  journal = {Cell},
  volume  = {185},
  number  = {4},
  pages   = {690--711.e45},
  year    = {2022},
  doi     = {10.1016/j.cell.2021.12.045},
  url     = {https://doi.org/10.1016/j.cell.2021.12.045}
}

@article{lange2022cellrank,
  title   = {{CellRank} for directed single-cell fate mapping},
  author  = {Lange, Marius and Bergen, Volker and Klein, Michal and Setty, Manu and Reuter, Bernhard and Bakhti, Mostafa and Lickert, Heiko and Ansari, Meshal and Schniering, Janine and Schiller, Herbert B. and others},
  journal = {Nature Methods},
  volume  = {19},
  pages   = {159--170},
  year    = {2022},
  doi     = {10.1038/s41592-021-01346-6},
  url     = {https://doi.org/10.1038/s41592-021-01346-6}
}

@article{li2023sctour,
  title   = {{scTour}: a deep learning architecture for robust inference and accurate prediction of cellular dynamics},
  author  = {Li, Qian},
  journal = {Genome Biology},
  volume  = {24},
  pages   = {149},
  year    = {2023},
  doi     = {10.1186/s13059-023-02988-9},
  url     = {https://doi.org/10.1186/s13059-023-02988-9}
}

@article{gorin2022velocity,
  title   = {{RNA} velocity unraveled},
  author  = {Gorin, Gennady and Fang, Meichen and Chari, Tara and Pachter, Lior},
  journal = {PLOS Computational Biology},
  volume  = {18},
  number  = {9},
  pages   = {e1010492},
  year    = {2022},
  doi     = {10.1371/journal.pcbi.1010492},
  url     = {https://doi.org/10.1371/journal.pcbi.1010492}
}

@article{sha2024tigon,
  title   = {Reconstructing growth and dynamic trajectories from single-cell transcriptomics data},
  author  = {Sha, Yutong and Qiu, Yuchi and Zhou, Peijie and Nie, Qing},
  journal = {Nature Machine Intelligence},
  volume  = {6},
  pages   = {25--39},
  year    = {2024},
  doi     = {10.1038/s42256-023-00763-w},
  url     = {https://doi.org/10.1038/s42256-023-00763-w}
}

@article{klein2025moscot,
  title   = {Mapping cells through time and space with {moscot}},
  author  = {Klein, Dominik and Palla, Giovanni and Lange, Marius and Klein, Michal and Piran, Zoe and Gander, Matthias and Meng-Papaxanthos, Laetitia and Sterr, Michael and Bastidas-Ponce, Aim{\'e}e and Tarquis-Medina, Marta and others},
  journal = {Nature},
  volume  = {638},
  pages   = {1065--1075},
  year    = {2025},
  doi     = {10.1038/s41586-024-08453-2},
  url     = {https://doi.org/10.1038/s41586-024-08453-2}
}

@article{tong2024improving,
  title   = {Improving and Generalizing Flow-Based Generative Models with Minibatch Optimal Transport},
  author  = {Tong, Alexander and Fatras, Kilian and Malkin, Nikolay and Huguet, Guillaume and Zhang, Yanlei and Rector-Brooks, Jarrid and Wolf, Guy and Bengio, Yoshua},
  journal = {Transactions on Machine Learning Research},
  year    = {2024},
  url     = {https://openreview.net/forum?id=CD9Snc73AW}
}

@inproceedings{austin2021structured,
  title     = {Structured Denoising Diffusion Models in Discrete State-Spaces},
  author    = {Austin, Jacob and Johnson, Daniel D. and Ho, Jonathan and Tarlow, Daniel and van den Berg, Rianne},
  booktitle = {Advances in Neural Information Processing Systems},
  volume    = {34},
  pages     = {17981--17993},
  year      = {2021},
  url       = {https://proceedings.neurips.cc/paper/2021/hash/958c530554f78bcd8e97125b70e6973d-Abstract.html}
}

@article{finak2015mast,
  title={MAST: a flexible statistical framework for assessing transcriptional changes and characterizing heterogeneity in single-cell RNA sequencing data},
  author={Finak, Greg and McDavid, Andrew and Yajima, Masanao and Deng, Jingyuan and Gersuk, Vivian and Shalek, Alex K. and Slichter, Chloe K. and Miller, Hannah W. and McElrath, M. Juliana and Prlic, Martin and Linsley, Peter S. and Gottardo, Raphael},
  journal={Genome Biology},
  volume={16},
  pages={278},
  year={2015},
  doi={10.1186/s13059-015-0844-5}
}

@article{santillan2008use,
  title={On the use of the hill functions in mathematical models of gene regulatory networks},
  author={Santill{\'a}n, Moisés},
  journal={Mathematical Modelling of Natural Phenomena},
  volume={3},
  number={2},
  pages={85--97},
  year={2008},
  publisher={EDP Sciences}
}

@inproceedings{lipman2023flow,
  title     = {Flow Matching for Generative Modeling},
  author    = {Lipman, Yaron and Chen, Ricky T. Q. and Ben-Hamu, Heli and Nickel, Maximilian and Le, Matthew},
  booktitle = {International Conference on Learning Representations},
  year      = {2023},
  url       = {https://openreview.net/forum?id=PqvMRDCJT9t}
}

@inproceedings{feydy2019interpolating,
  title={Interpolating between optimal transport and mmd using sinkhorn divergences},
  author={Feydy, Jean and S{\'e}journ{\'e}, Thibault and Vialard, Fran{\c{c}}ois-Xavier and Amari, Shun-ichi and Trouv{\'e}, Alain and Peyr{\'e}, Gabriel},
  booktitle={The 22nd international conference on artificial intelligence and statistics},
  pages={2681--2690},
  year={2019},
  organization={PMLR}
}

@article{lotfollahi2019scgen,
  title   = {{scGen} predicts single-cell perturbation responses},
  author  = {Lotfollahi, Mohammad and Wolf, F. Alexander and Theis, Fabian J.},
  journal = {Nature Methods},
  volume  = {16},
  pages   = {715--721},
  year    = {2019},
  doi     = {10.1038/s41592-019-0494-8},
  url     = {https://doi.org/10.1038/s41592-019-0494-8}
}

@article{lotfollahi2023cpa,
  title   = {Predicting cellular responses to complex perturbations in high-throughput screens},
  author  = {Lotfollahi, Mohammad and Klimovskaia Susmelj, Anna and De Donno, Carlo and Hetzel, Leon and Ji, Yuge and Ibarra, Ignacio L. and Srivatsan, Sanjay R. and Naghipourfar, Mohsen and Daza, Riza M. and Martin, Beth and others},
  journal = {Molecular Systems Biology},
  volume  = {19},
  number  = {6},
  pages   = {e11517},
  year    = {2023},
  doi     = {10.15252/msb.202211517},
  url     = {https://doi.org/10.15252/msb.202211517}
}

@inproceedings{hetzel2022chemcpa,
  title     = {Predicting Cellular Responses to Novel Drug Perturbations at a Single-Cell Resolution},
  author    = {Hetzel, Leon and B{\"o}hm, Simon and Kilbertus, Niki and G{\"u}nnemann, Stephan and Lotfollahi, Mohammad and Theis, Fabian J.},
  booktitle = {Advances in Neural Information Processing Systems},
  volume    = {35},
  year      = {2022},
  url       = {https://proceedings.neurips.cc/paper_files/paper/2022/hash/aa933b5abc1be30baece1d230ec575a7-Abstract-Conference.html}
}

@article{bunne2023cellot,
  title   = {Learning single-cell perturbation responses using neural optimal transport},
  author  = {Bunne, Charlotte and Stark, Stefan G. and Gut, Gabriele and Sarabia del Castillo, Jacobo and Levesque, Mitch and Lehmann, Kjong-Van and Pelkmans, Lucas and Krause, Andreas and R{\"a}tsch, Gunnar},
  journal = {Nature Methods},
  volume  = {20},
  pages   = {1759--1768},
  year    = {2023},
  doi     = {10.1038/s41592-023-01969-x},
  url     = {https://doi.org/10.1038/s41592-023-01969-x}
}

@article{theodoris2023geneformer,
  title   = {Transfer learning enables predictions in network biology},
  author  = {Theodoris, Christina V. and Xiao, Ling and Chopra, Anant and Chaffin, Mark D. and Al Sayed, Zain and Hill, Matthew C. and Mantineo, Heather and Brydon, Elizabeth M. and Zeng, Zexian and Liu, X. Shirley and Ellinor, Patrick T.},
  journal = {Nature},
  volume  = {618},
  pages   = {616--624},
  year    = {2023},
  doi     = {10.1038/s41586-023-06139-9},
  url     = {https://doi.org/10.1038/s41586-023-06139-9}
}

@article{cui2024scgpt,
  title   = {{scGPT}: toward building a foundation model for single-cell multi-omics using generative {AI}},
  author  = {Cui, Haotian and Wang, Chloe and Maan, Hassaan and Pang, Kuan and Luo, Fengning and others},
  journal = {Nature Methods},
  volume  = {21},
  pages   = {1470--1480},
  year    = {2024},
  doi     = {10.1038/s41592-024-02201-0},
  url     = {https://doi.org/10.1038/s41592-024-02201-0}
}

@article{hao2024scfoundation,
  title   = {Large-scale foundation model on single-cell transcriptomics},
  author  = {Hao, Minsheng and Gong, Jing and Zeng, Xin and Liu, Chiming and Guo, Yucheng and Cheng, Xingyi and Wang, Taifeng and Ma, Jianzhu and Zhang, Xuegong and Song, Le},
  journal = {Nature Methods},
  volume  = {21},
  pages   = {1481--1491},
  year    = {2024},
  doi     = {10.1038/s41592-024-02305-7},
  url     = {https://doi.org/10.1038/s41592-024-02305-7}
}

@article{lotfollahi2022scarches,
  title   = {Mapping single-cell data to reference atlases by transfer learning},
  author  = {Lotfollahi, Mohammad and Naghipourfar, Mohsen and Luecken, Malte D. and Khajavi, Matin and B{\"u}ttner, Maren and Wagenstetter, Melanie and Avsec, {\v{Z}}iga and Gayoso, Adam and Yosef, Nir and Interlandi, Marta and others},
  journal = {Nature Biotechnology},
  volume  = {40},
  pages   = {121--130},
  year    = {2022},
  doi     = {10.1038/s41587-021-01001-7},
  url     = {https://doi.org/10.1038/s41587-021-01001-7}
}

@article{gillespie1977ssa,
  title   = {Exact stochastic simulation of coupled chemical reactions},
  author  = {Gillespie, Daniel T.},
  journal = {The Journal of Physical Chemistry},
  volume  = {81},
  number  = {25},
  pages   = {2340--2361},
  year    = {1977},
  doi     = {10.1021/j100540a008},
  url     = {https://doi.org/10.1021/j100540a008}
}

@article{peccoud1995twostate,
  title   = {Markovian modeling of gene-product synthesis},
  author  = {Peccoud, Jean and Ycart, Bernard},
  journal = {Theoretical Population Biology},
  volume  = {48},
  number  = {2},
  pages   = {222--234},
  year    = {1995},
  doi     = {10.1006/tpbi.1995.1027},
  url     = {https://doi.org/10.1006/tpbi.1995.1027}
}

@article{raj2006bursting,
  title   = {Stochastic mRNA synthesis in mammalian cells},
  author  = {Raj, Arjun and Peskin, Charles S. and Tranchina, Daniel and Vargas, Diana Y. and Tyagi, Sanjay},
  journal = {PLOS Biology},
  volume  = {4},
  number  = {10},
  pages   = {e309},
  year    = {2006},
  doi     = {10.1371/journal.pbio.0040309},
  url     = {https://doi.org/10.1371/journal.pbio.0040309}
}

@article{shahrezaei2008bursting,
  title   = {Analytical distributions for stochastic gene expression},
  author  = {Shahrezaei, Vahid and Swain, Peter S.},
  journal = {Proceedings of the National Academy of Sciences},
  volume  = {105},
  number  = {45},
  pages   = {17256--17261},
  year    = {2008},
  doi     = {10.1073/pnas.0803850105},
  url     = {https://doi.org/10.1073/pnas.0803850105}
}

@article{suter2011bursting,
  title   = {Mammalian genes are transcribed with widely different bursting kinetics},
  author  = {Suter, David M. and Molina, Nacho and Gatfield, David and Schneider, Kim and Schibler, Ueli and Naef, Felix},
  journal = {Science},
  volume  = {332},
  number  = {6028},
  pages   = {472--474},
  year    = {2011},
  doi     = {10.1126/science.1198817},
  url     = {https://doi.org/10.1126/science.1198817}
}

@article{munsky2012noise,
  title   = {Using gene expression noise to understand gene regulation},
  author  = {Munsky, Brian and Neuert, Gregor and van Oudenaarden, Alexander},
  journal = {Science},
  volume  = {336},
  number  = {6078},
  pages   = {183--187},
  year    = {2012},
  doi     = {10.1126/science.1216379},
  url     = {https://doi.org/10.1126/science.1216379}
}

@article{aibar2017scenic,
  title   = {{SCENIC}: single-cell regulatory network inference and clustering},
  author  = {Aibar, Sara and Gonz{\'a}lez-Blas, Carmen Bravo and Moerman, Thomas and Huynh-Thu, V\^{a}n Anh and Imrichov{\'a}, Hana and Hulselmans, Gert and Rambow, Florian and Marine, Jean-Christophe and Geurts, Pierre and Aerts, Jan and others},
  journal = {Nature Methods},
  volume  = {14},
  pages   = {1083--1086},
  year    = {2017},
  doi     = {10.1038/nmeth.4463},
  url     = {https://doi.org/10.1038/nmeth.4463}
}

@article{fournie2026mechanisticbridge,
  title   = {Cell trajectory inference based on {Schr\"odinger} problem and a mechanistic model of stochastic gene expression},
  author  = {Fourni{\'e}, Cl{\'e}mence and Ventre, Elias and Herbach, Ulysse and Baradat, Aymeric and Gandrillon, Olivier and Crauste, Fabien},
  journal = {npj Systems Biology and Applications},
  volume  = {12},
  pages   = {120},
  year    = {2026},
  doi     = {10.1038/s41540-026-00743-x},
  url     = {https://doi.org/10.1038/s41540-026-00743-x}
}

@article{risso2018zinbwave,
  title   = {A general and flexible method for signal extraction from single-cell {RNA-seq} data},
  author  = {Risso, Davide and Perraudeau, Fanny and Gribkova, Svetlana and Dudoit, Sandrine and Vert, Jean-Philippe},
  journal = {Nature Communications},
  volume  = {9},
  pages   = {284},
  year    = {2018},
  doi     = {10.1038/s41467-017-02554-5},
  url     = {https://doi.org/10.1038/s41467-017-02554-5}
}

@article{eraslan2019dca,
  title   = {Single-cell {RNA-seq} denoising using a deep count autoencoder},
  author  = {Eraslan, G{\"o}kcen and Simon, Lukas M. and Mircea, Maria and Mueller, Nikola S. and Theis, Fabian J.},
  journal = {Nature Communications},
  volume  = {10},
  pages   = {390},
  year    = {2019},
  doi     = {10.1038/s41467-018-07931-2},
  url     = {https://doi.org/10.1038/s41467-018-07931-2}
}

@article{marouf2020scgan,
  title   = {Realistic in silico generation and augmentation of single-cell {RNA-seq} data using generative adversarial networks},
  author  = {Marouf, Mohamed and Machart, Pierre and Bansal, Vikas and Kilian, Christoph and Magruder, Daniel S. and Krebs, Christian F. and Bonn, Stefan},
  journal = {Nature Communications},
  volume  = {11},
  pages   = {166},
  year    = {2020},
  doi     = {10.1038/s41467-019-14018-z},
  url     = {https://doi.org/10.1038/s41467-019-14018-z}
}

@article{gayoso2021totalvi,
  title   = {Joint probabilistic modeling of single-cell multi-omic data with {totalVI}},
  author  = {Gayoso, Adam and Steier, Zoia and Lopez, Romain and Regier, Jeffrey and Nazor, Kristopher L. and Streets, Aaron and Yosef, Nir},
  journal = {Nature Methods},
  volume  = {18},
  pages   = {272--282},
  year    = {2021},
  doi     = {10.1038/s41592-020-01050-x},
  url     = {https://doi.org/10.1038/s41592-020-01050-x}
}

@article{ashuach2023multivi,
  title   = {{MultiVI}: deep generative model for the integration of multimodal data},
  author  = {Ashuach, Tal and Gabitto, Mariano I. and Koodli, Rohan V. and Saldi, Giuseppe-Antonio and Jordan, Michael I. and Yosef, Nir},
  journal = {Nature Methods},
  volume  = {20},
  pages   = {1222--1231},
  year    = {2023},
  doi     = {10.1038/s41592-023-01909-9},
  url     = {https://doi.org/10.1038/s41592-023-01909-9}
}
\bibliographystyle{iclr2027_conference}

\clearpage

\appendix

\section{Mechanistic Model Specification}
\label{app:mechanism_details}

This section provides the dataset-specific parameterization and numerical
details of the structured-state model in
Section~\ref{sec:mechanism}.
For every temporal split, all parameters described below are estimated,
selected, or calibrated using only the permitted training populations.

\subsection{Regulatory Production and Bursting Stochasticity}
\label{app:regulatory_burst}

\paragraph{Normalized Hill regulation.}
For gene $g$, let $\mathcal A_g$ and $\mathcal I_g$ denote its activating
and inhibitory regulators, respectively. The GRN-driven production rate is
represented by the normalized Hill function
\begin{equation}
p_g(\vx,s,\vu)
=
g_{s,g}(\vu)\,\alpha_g
\frac{
\rho_g+\displaystyle\sum_{j\in\mathcal A_g} k_{jg}x_j^{h_g}
}{
1+\displaystyle\sum_{j\in\mathcal A_g}x_j^{h_g}
+\displaystyle\sum_{\ell\in\mathcal I_g}x_\ell^{h_g}
},
\label{eq:normalized_hill}
\end{equation}
where $\rho_g$ is the basal regulatory term, $\alpha_g$ sets the production
scale, $k_{jg}$ specifies the strength of activating interaction
$j\rightarrow g$, $h_g$ is the Hill coefficient, and $g_{s,g}(\vu)$ captures
developmental-state- and protocol-dependent modulation.

\paragraph{Chemical-Langevin bursting.}
For genes assigned to the Chemical-Langevin (CLE) regime, transcriptional
bursting is represented through the parameter $\beta_g$, giving the
production-noise term
\begin{equation}
\sqrt{\frac{2p_g(\vx,s,\vu)}{\beta_g}}\,dW_g^{\mathrm{prod}}(t).
\label{eq:cle_burst}
\end{equation}
Thus, the production-associated variance rate in this branch is
$2p_g/\beta_g$. When raw count information is available, $\beta_g$ is informed by gene-level
count dispersion. Dataset-specific regime assignments and stochastic
parameter settings are given in Appendix~\ref{app:lowcopy}.

\paragraph{Numerical integration.}
The CLE branch is integrated using Euler--Maruyama. Diffusion amplitudes are
evaluated using $\max(p_g,0)$ and $\max(x_g,0)$, with a numerical floor of
$10^{-8}$ inside the square root. After each step, expression states are
projected onto the nonnegative domain,
$x_g\leftarrow\max(0,x_g)$, so transient negative Euler proposals are not
propagated into subsequent drift or diffusion evaluations.

\subsection{Low-Copy Compound-Poisson Bursting}
\label{app:lowcopy}

For genes assigned to the low-copy regime, the continuous CLE production
update is replaced by an explicit compound-Poisson bursting process:
\begin{equation}
N_g
\sim
\operatorname{Poisson}
\left(
\frac{p_g}{b_g}\Delta t
\right),
\qquad
J_g\mid N_g
\sim
\operatorname{Gamma}(N_g,b_g),
\label{eq:compound_poisson}
\end{equation}
where $b_g$ is the mean burst size (the scale parameter of the Gamma
distribution). This parameterization preserves the mean production increment,
$\mathbb E[J_g]=p_g\Delta t$, while giving
$\operatorname{Var}(J_g)=2p_gb_g\Delta t$.

The expression state is updated as
\begin{equation}
x_g(t+\Delta t)
=
x_g(t)e^{-\gamma_g(s_i(t))\Delta t}
+
J_g.
\label{eq:app_lowcopy}
\end{equation}
Values below $4\times10^{-4}$ are snapped to zero after the update. This
threshold is numerical and does not introduce an additional biological state.

The CLE parameter $\beta_g$ and the compound-Poisson parameter $b_g$ are
distinct parameterizations of production-associated bursting stochasticity:
$\beta_g$ controls the continuous production-noise variance in the CLE branch,
whereas $b_g$ is the mean discrete burst size in the low-copy branch. The two
branches are mutually exclusive for a given gene.

\paragraph{Regime assignment.}
The stochastic regime is fixed for each core gene rather than selected
dynamically from its instantaneous expression level. WOT-MEF and SC-islet use
the low-copy branch for all core genes (41/41 and 45/45, respectively).
For iPSC-CM, nine genes
(\textit{OCT4}, \textit{TBXT}, \textit{MESP1}, \textit{NKX2-5},
\textit{GATA4}, \textit{TNNT2}, \textit{MYL7}, \textit{MEF2C}, and
\textit{NANOG})
use the low-copy branch, while the remaining 24 core genes use the CLE branch.
The WOT-MEF assignment was selected from candidate low-copy sets using
training-day mean per-gene KS and then held fixed across temporal splits.

When raw count information is available, we define the dispersion-derived
stochastic scale
$\eta_g = \frac{2}{\mathrm{Fano}_g}.$
For genes assigned to the CLE branch, we set $\beta_g=\eta_g$, whereas for
genes assigned to the low-copy branch, we set $b_g=\eta_g$. Thus, the same
dispersion-derived numerical scale is used under the two branch-specific
stochastic parameterizations.

\begin{center}
\begin{tabular}{lcccl}
\toprule
dataset & core genes & low-copy & CLE & stochastic parameter \\
\midrule
WOT-MEF  & 41 & 41 & 0  & shared $b_g=0.05$ \\
SC-islet & 45 & 45 & 0  & $b_g=\eta_g$ \\
iPSC-CM  & 33 & 9  & 24 & $b_g=\eta_g$ or $\beta_g=\eta_g$, by regime \\
\bottomrule
\end{tabular}
\end{center}

For WOT-MEF, raw UMI counts are unavailable, so the low-copy branch instead
uses a shared value $b_g=0.05$. Its training-day calibration is weakly
sensitive over the tested range $b_g\in[0.02,0.1]$.



\subsection{State-Transition Hazard Parameterization}
\label{app:state_transition_para}

For each admissible developmental edge $e=(s,s')$, the transition rate is
\begin{equation}
q_{e,i}(t)
=
q_e^{\max}\Phi_e(\vx_i;k_e)\eta_{e,i}
+
\beta_e t
+
\kappa_e u(t),
\label{eq:transition_hazard}
\end{equation}
where the transition-specific regulatory propensity is represented by a
Hill function,
\begin{equation}
\Phi_e(\vx_i;k_e)
=
\frac{s_{e,i}^{H}}
{k_e^{H}+s_{e,i}^{H}},
\qquad
s_{e,i}
=
\sum_{g\in\mathcal G_e}x_{i,g},
\label{eq:transition_hill}
\end{equation}
with $\mathcal G_e$ denoting the set of trigger genes associated with
transition $e$, $k_e$ the corresponding half-activation threshold, and
$H$ the Hill coefficient. The term $\beta_e t$ captures edge-specific
temporal progression, while $\kappa_e u(t)$ represents protocol-dependent
modulation where applicable.

The multiplicative factor $\eta_{e,i}$ is a cell-specific log-normal random
effect drawn once for each simulated cell and retained over its trajectory,
thereby representing persistent rather than step-wise heterogeneity.
Transitions not contained in the curated developmental topology are assigned
zero rate. The topology, trigger-gene sets, and protocol-sensitive edges are
specified separately for each biological system.
\subsection{Population Expansion and Depletion}

When differential population expansion or depletion is included, each simulated cell is assigned a population weight evolving according to
\begin{equation}
    \frac{dw_i(t)}{dt}
    =
    r_{s_i(t)}(t)w_i(t).
\end{equation}
The state-dependent net rate is parameterized using up to two logistic phases,
\begin{equation}
    r_s(t)
    =
    r_s^{(1)}
    \sigma
    \left(
        \frac{t-t_s^{(1)}}{\tau}
    \right)
    +
    r_s^{(2)}
    \sigma
    \left(
        \frac{t-t_s^{(2)}}{\tau}
    \right),
    \label{eq:app_growth_rate}
\end{equation}
where $r_s^{(1)}$ and $r_s^{(2)}$ are signed amplitudes,
$t_s^{(1)}$ and $t_s^{(2)}$ are state-specific temporal midpoints,
and $\tau$ is a shared transition width.
Positive amplitudes represent net expansion and negative amplitudes net
depletion.

The rate is re-evaluated at every integration step from the cell's current
state.
Consequently, both continuous temporal progression and discrete state
transitions can alter a cell's subsequent population contribution.

At prediction time, cells are sampled according to
\begin{equation}
    \bar w_i(t)
    =
    \frac{w_i(t)}
    {\sum_j w_j(t)}
\end{equation}
while retaining $(\vx_i,s_i)$ jointly.
For datasets using a fixed simulated population without an explicit
growth/depletion component, $w_i(t)\equiv1$ and this step reduces to uniform
joint sampling.

\clearpage

\section{Mechanistic Model Fitting and Biological Priors}
\label{app:mechanism_inference}

This section describes how the mechanistic model is fitted to the observed
training populations. We distinguish fixed biological priors from fitted
kinetic parameters, define the calibration objective and optimization
procedure, and specify the dataset-specific developmental-state and gene
regulatory network (GRN) topologies. For each temporal split, fitted
parameters are estimated using only observations within the corresponding
training window.

\subsection{Fixed priors and fitted parameters}
\label{app:inference_scope}

The mechanistic model separates structural biological priors from kinetic
parameters estimated from data.

\paragraph{Structural biological priors.}
The core-gene panel, developmental-state set and admissible transitions,
transition-specific trigger genes, signed GRN topology, Hill exponents, and
low-copy gene assignments are specified before kinetic parameter fitting and
held fixed across temporal splits. These quantities define the biological
structure of the simulator and are not optimized against the forecast target.
Dataset-specific developmental-state graphs and GRN specifications are given
in Section~\ref{app:inference_grn}.

\paragraph{Fitted kinetic parameters.}
For each temporal split, a low-dimensional parameter vector $\theta$ is
estimated from the corresponding training populations. The fitted parameters
control developmental-state transition intensities, transition gating,
cell-to-cell heterogeneity, protocol effects where applicable, and population
growth or depletion. Table~\ref{tab:param_layout} summarizes the parameter
blocks.

\begin{table}[ht]
\centering
\caption{Free parameters of the mechanistic model. $E$ denotes the number of
admissible developmental-state transitions and $S_g$ the number of states
with fitted population-growth parameters.}
\label{tab:param_layout}
\small
\begin{tabular}{llcl}
\toprule
Parameter block & Meaning & Dimension & Datasets \\
\midrule
$\log q_{\max,e}$ &
maximum transition intensity &
$E$ & all \\

$\log \lambda_0$ &
state-transition leak intensity &
$1$ & WOT-MEF, iPSC-CM \\

$\log \sigma_{\mathrm{het}}$ &
cell-level transition heterogeneity &
$1$ & all \\

$\log k_{\mathrm{trig},e}$ &
trigger half-saturation &
$E$ & all \\

$\log \kappa_c$ &
protocol-condition effects &
$3/1/0$ & WOT-MEF/iPSC-CM/SC-islet \\

$\beta_e$ &
edge-specific temporal-progression coefficient &
$E$ & WOT-MEF, iPSC-CM \\

$(r_{\max,s},t_{0,s})$ &
population growth/depletion parameters &
$2S_g$ & WOT-MEF \\
\bottomrule
\end{tabular}
\end{table}

The resulting parameter vectors contain 33 parameters for WOT-MEF, 18 for
iPSC-CM, and 13 for SC-islet. For SC-islet, the
EndoPrec$\rightarrow$SC-$\alpha$ transition is inactive in the adopted state
graph, leaving 11 active optimization coordinates.

For WOT-MEF, the protocol terms comprise $\kappa_{2\mathrm{i}}$ on
MET$\rightarrow$IPS, $\kappa_{\mathrm{serum}}$ on
Epithelial$\rightarrow$Neural, and $\kappa_{\mathrm{serum,epi}}$ on
MET$\rightarrow$Epithelial. iPSC-CM uses a single
$\kappa_{\mathrm{WntC59}}$ term. SC-islet uses no protocol-specific
covariate because its two experimental arms are treated as replicates of the
same differentiation protocol.

\subsection{Calibration objective}
\label{app:inference_objective}

The mechanistic simulator defines a stochastic population process and does not
provide a tractable likelihood over observed cells. We therefore estimate its
kinetic parameters by matching simulated and observed developmental-state
compositions.

Let $f_{ds}(\theta)$ denote the simulated fraction of cells in developmental
state $s$ at training day $d$, obtained by propagating a population of
$N_{\mathrm{cal}}$ simulated cells, and let $\hat f_{ds}$ denote the
corresponding empirical fraction among state-annotated cells. The calibration
objective is

\begin{equation}
\mathcal{L}(\theta)
=
\frac{1}{|\mathcal{D}_{\mathrm{tr}}|S}
\sum_{d\in\mathcal{D}_{\mathrm{tr}}}
\sum_{s=1}^{S}
\left(
\sqrt{f_{ds}(\theta)}
-
\sqrt{\hat f_{ds}}
\right)^2 ,
\label{eq:m0_objective}
\end{equation}

where $\mathcal{D}_{\mathrm{tr}}$ contains only the observed training days for
the corresponding temporal split. The square-root transformation reduces the
dominance of highly abundant states and increases sensitivity to
lower-frequency fates.

For WOT-MEF, state-composition discrepancies are evaluated under the
corresponding culture condition at each training day; combinations absent
from either the simulated or observed population are excluded rather than
zero-filled. For SC-islet, the objective additionally includes a small
worst-case residual penalty and is averaged over two fixed simulation seeds.
Specifically,

\begin{equation}
\mathcal{L}_{\mathrm{islet}}(\theta)
=
\frac{1}{2}
\sum_{k=1}^{2}
\left[
\overline{e^{(k)}}
+
0.05\max_{d,s}e^{(k)}_{ds}
\right],
\end{equation}

where
$e^{(k)}_{ds}
=
(\sqrt{f^{(k)}_{ds}(\theta)}-\sqrt{\hat f_{ds}})^2$.
Day~0 is treated as the initial condition and excluded from this objective.

We use $N_{\mathrm{cal}}=200$ simulated cells for WOT-MEF and iPSC-CM and
$N_{\mathrm{cal}}=300$ for SC-islet. Simulation seeds are fixed during
optimization (one seed for WOT-MEF and iPSC-CM and two for SC-islet), making
the numerical objective deterministic with respect to $\theta$.

\subsection{Optimization and initialization}
\label{app:inference_optim}

Because the calibration objective is evaluated through stochastic population
simulation with discrete state transitions, we use derivative-free
optimization.

\paragraph{WOT-MEF and iPSC-CM.}
Equation~\ref{eq:m0_objective} is minimized using adaptive Nelder--Mead
(\texttt{scipy.optimize.minimize}) with
$x_{\mathrm{tol}}=3\times10^{-2}$ and
$f_{\mathrm{tol}}=10^{-2}$. WOT-MEF uses a budget of 150 iterations and at
most 3000 objective evaluations, whereas iPSC-CM uses 300 iterations.

\paragraph{SC-islet.}
We use cyclic coordinate search over the 11 active coordinates. For each
coordinate $j$, candidate offsets
\[
\delta\in\{-1,-0.5,-0.25,0,0.25,0.5,1\}
\]
are evaluated in log-parameter space and the best candidate is retained when
it decreases the objective by more than $10^{-4}$. Three complete sweeps are
performed, with the step grid halved after each sweep.

\paragraph{Initialization.}
SC-islet uses a training-data-derived initialization. For each developmental
edge, $q_{\max,e}$ is initialized from the observed training-window change in
destination-state abundance relative to source-state occupancy, while
$k_{\mathrm{trig},e}$ is initialized from the corresponding trigger-gene
activity in source-state cells.

All fitted parameter vectors are stored separately for each temporal split and
simulator version. No held-out forecast population is used in the calibration
objective or optimization.

\subsection{Dataset-specific biological priors}
\label{app:inference_grn}

The mechanistic model uses two forms of dataset-specific biological structure:
a developmental-state transition graph and a signed regulatory network over
the mechanistic core genes. Both are fixed before kinetic parameter fitting.

\paragraph{AI-assisted construction and verification of biological priors.}
We employ a two-stage, literature-guided procedure to construct
system-specific mechanistic priors, separating candidate network
construction from independent evidence verification.

\textbf{Stage 1: Literature-based network construction.}
For each dataset, a construction agent is provided with the species,
observed cell types, developmental stages, and relevant differentiation
or reprogramming process.
The agent first identifies candidate core regulatory genes from
published studies of lineage specification, cell identity, and
developmental transitions.
Core regulators are selected based on reported functional roles
in the corresponding biological process, rather than solely on
expression variability or correlations in the forecasting dataset.

The agent subsequently searches for experimentally investigated
regulatory interactions among the candidate genes, prioritizing
genetic perturbations, gain- and loss-of-function experiments,
transcription-factor binding assays, and functional reporter assays.
For each candidate interaction, it produces a structured evidence
record containing:
(i) regulator,
(ii) target,
(iii) activation or repression sign,
(iv) supporting experimental findings, and
(v) bibliographic reference.
The species, cell type, and experimental context are additionally
recorded to assess the relevance of the evidence to the target
biological system.

\textbf{Stage 2: Independent evidence verification.}
A separate verification agent examines the cited publications
independently of the construction agent's interpretation.
For each candidate interaction, it verifies:
(i) the existence and bibliographic identity of the cited study;
(ii) whether the reported experimental results support the proposed
regulator--target relationship;
(iii) whether the evidence supports the assigned regulatory sign;
(iv) whether the experimental context is compatible with the target
biological system; and
(v) whether contradictory experimental findings have been reported.
Verification is based on the reported experimental observations,
rather than solely on the construction agent's evidence summaries.

We distinguish direct regulatory evidence from indirect functional
or pathway-level support.
In particular, transcription-factor binding alone is not considered
sufficient to establish activation or repression, while
perturbation-induced expression changes do not necessarily imply
direct transcriptional regulation.
Each candidate interaction is classified as supported,
indirectly supported, insufficiently supported, or conflicting.
Interactions with ambiguous or contradictory evidence are flagged
for further review rather than automatically accepted.

\textbf{Final network specification.}
The resulting mechanistic prior is represented as a compact signed,
directed GRN.
The adopted regulatory interactions, their signs, experimental
evidence, and supporting references are documented in
Tables~\ref{tab:grn_ipsc}--\ref{tab:grn_islet}.
The developmental-state transition topologies and their associated
trigger-gene sets are specified separately in
Table~\ref{tab:ctmc_topologies}.
All structural priors are fixed before kinetic parameter fitting
and are not optimized using held-out future populations.

\subsubsection{Developmental-state topology}

Each admissible developmental transition is associated with a set of
regulatory trigger genes whose normalized expression modulates the transition
propensity through the Hill-type gating function described in
Appendix~\ref{app:state_transition_para}. Transitions driven primarily by an
experimental input are indicated separately.

\begin{table}[ht]
\centering
\caption{Dataset-specific developmental-state transition priors. Each
admissible transition and its trigger-gene set are fixed before kinetic
parameter fitting. \texttt{None} denotes transitions driven primarily by an
experimental input rather than an endogenous trigger score.}
\label{tab:ctmc_topologies}
\small
\begin{tabular}{lll}
\toprule
Dataset & Transition & Trigger genes \\
\midrule

\multirow{6}{*}{WOT-MEF}
 & Stromal $\rightarrow$ MET &
   \texttt{None} (Dox) \\
 & MET $\rightarrow$ Stromal &
   \textit{Zeb1, Zeb2, Snai1, Snai2, Twist1} \\
 & MET $\rightarrow$ IPS &
   \textit{Nanog, Tfap4, Irf6, Cbfa2t3, Gli2, Ovol1, Esrrb} \\
 & MET $\rightarrow$ Epithelial &
   \textit{Cdh1, Epcam} \\
 & Epithelial $\rightarrow$ Trophoblast &
   \textit{Cdx2, Elf5, Gata3} \\
 & Epithelial $\rightarrow$ Neural &
   \textit{Pax6, Sox1, Nes} \\
\midrule

\multirow{5}{*}{iPSC-CM}
 & IPSC $\rightarrow$ MES &
   \texttt{None} (CHIR pulse) \\
 & MES $\rightarrow$ CMES &
   \textit{TBXT, EOMES} \\
 & CMES $\rightarrow$ PROG &
   \textit{MESP1, KDR, PDGFRA} \\
 & PROG $\rightarrow$ CM &
   \textit{NKX2-5, GATA4, MEF2C} \\
 & PROG $\rightarrow$ CF &
   \textit{PBX1, PITX2, VIM} \\
\midrule

\multirow{6}{*}{SC-islet}
 & Prog $\rightarrow$ EndoProg &
   \texttt{None} (Notch; \textit{HES1}-repressed) \\
 & EndoProg $\rightarrow$ EndoPrec &
   \textit{NEUROG3, NEUROD1} \\
 & EndoPrec $\rightarrow$ SC-$\beta$ &
   \textit{NKX6-1, ISL1, PDX1} \\
 & EndoPrec $\rightarrow$ SC-EC &
   \textit{LMX1A, TPH1} \\
 & EndoPrec $\rightarrow$ SC-$\alpha$ &
   \textit{ARX, IRX2} (inactive) \\
 & EndoPrec $\rightarrow$ SST &
   \textit{HHEX, SST} \\
\bottomrule
\end{tabular}
\end{table}

The WOT-MEF topology contains a branching developmental graph rooted in the
stromal state together with a MET$\rightarrow$Stromal reverse transition
representing reversion. The iPSC-CM topology explicitly branches from the
progenitor state into cardiomyocyte (CM) and cardiac-fibroblast (CF) fates.
For SC-islet, the EndoPrec$\rightarrow$SC-$\alpha$ transition is inactive in
the final specification and is excluded from parameter optimization.

\subsubsection{Gene-regulatory topology}

Only regulatory interactions included in the dataset-specific prior GRN enter
the production functions in the mechanistic simulator. Each interaction is
specified by its regulator, target, and sign; genes without an incoming
regulatory edge use state-dependent basal production. 
The adopted networks contain 39 signed edges over 33 core genes
for iPSC-CM (35 activating and 4 repressive), 25 regulatory terms
over 41 core genes for WOT-MEF (20 activating and 5 repressive),
and 19 terms over 45 core genes for SC-islet
(12 activating and 7 repressive). Tables~\ref{tab:grn_ipsc}, \ref{tab:grn_mef} and \ref{tab:grn_islet} list every interaction
with its sign, the supporting experimental evidence, and the corresponding references.

\begingroup
\small
\setlength{\tabcolsep}{4pt}
\renewcommand{\arraystretch}{1.12}

\setlength{\LTleft}{0pt}
\setlength{\LTright}{0pt plus 1fill}
\setlength{\LTcapwidth}{\linewidth}
\captionsetup{width=\linewidth}

\setlength{\grnwidth}{%
  \dimexpr\linewidth-8\tabcolsep\relax
}

\begin{longtable}{@{}
  L{0.135\grnwidth}
  L{0.135\grnwidth}
  >{\centering\arraybackslash}p{0.06\grnwidth}
  L{0.44\grnwidth}
  L{0.23\grnwidth}
@{}}
\caption{Regulatory edges of the mechanistic model, iPSC-CM (iPSC $\rightarrow$ cardiomyocyte).}\label{tab:grn_ipsc}\\
\toprule Regulator & Target & Sign & Experimental evidence & Reference \\ \midrule \endfirsthead
\toprule Regulator & Target & Sign & Experimental evidence & Reference \\ \midrule \endhead
\bottomrule \endfoot
SOX2 & OCT4 & $+$ & Oct4 and Sox2 bind a composite sox-oct element in the Pou5f1 distal enhancer (ChIP in living mouse and human ESCs); Sox2 knockdown reduces Pou5f1 enhancer activity and endogenous Oct4 expression: positive loop. [mouse and human embryonic stem cells] & Chew et al. 2005 (PMID 15988017); Masui et al. 2007 (PMID 17515932) \\
NANOG & OCT4 & $+$ & In ESCs, Oct4 expression is activated by Nanog (and FoxD3); knocking down Nanog reduces Oct4 expression (Oct4 also limits itself by negative autoregulation). [mouse embryonic stem cells] & Pan et al. 2006 (PMID 16790525); Boyer et al. 2005 (PMID 16153702) \\
OCT4 & SOX2 & $+$ & Oct4/Sox2 bind the sox-oct element of the Sox2 enhancer (ChIP, mouse and human ESCs); Oct4 knockdown reduces Sox2 enhancer activity and endogenous Sox2 expression. [mouse and human embryonic stem cells] & Chew et al. 2005 (PMID 15988017); Tomioka et al. 2002 (PMID 12136102) \\
NANOG & SOX2 & $+$ & NANOG co-occupies the SOX2 promoter together with OCT4 and SOX2 (part of the reported autoregulatory core circuitry). Binding evidence only: no NANOG perturbation showing a change in SOX2 was found, so the $+$ sign is inferred. [human embryonic stem cells (genome-wide ChIP-chip)] & Boyer et al. 2005 (PMID 16153702) \\
OCT4 & NANOG & $+$ & A conserved composite sox-oct element in the Nanog proximal promoter is essential for its expression; Oct4 and Sox2 bind it (EMSA, ChIP in mouse and human ESCs), and Oct4 or Sox2 RNAi reduces Nanog promoter activity. [mouse and human embryonic stem cells] & Rodda et al. 2005 (PMID 15860457); Kuroda et al. 2005 (PMID 15743839) \\
SOX2 & NANOG & $+$ & Sox2 (with Oct4) binds the Nanog promoter sox-oct element in living mouse and human ESCs; Sox2 knockdown links Sox2 to Nanog promoter activity. [mouse and human embryonic stem cells] & Rodda et al. 2005 (PMID 15860457); Kuroda et al. 2005 (PMID 15743839) \\
WNT8A & CTNNB1 & $+$ & In hESC cardiomyocyte differentiation, expression analysis plus small-molecule pathway inhibitors suggest WNT3 and WNT8A act through FZD7 and canonical beta-catenin signalling to regulate BRACHYURY and mesoderm induction. WNT8A itself was not perturbed. [human embryonic stem cells (cardiac differentiation)] & Mazzotta et al. 2016 (PMID 27641648); Lu et al. 2011 (PMID 21911385) \\
CTNNB1 & DKK1 & $+$ & Activating canonical signalling (Wnt1, Wnt3a-conditioned medium, lithium, active beta-catenin/TCF4/LRP6) induces human DKK1 transcription through multiple beta-catenin/TCF4 sites in its promoter and raises DKK1 RNA and protein: a negative feedback loop. [human cell lines (incl. colon cancer cells)] & Gonzalez-Sancho et al. 2005 (PMID 15592505); Niida et al. 2004 (PMID 15378020) \\
CTNNB1 & TBXT & $+$ & Wnt-responsive (TCF/beta-catenin reporter$+$) ES cells express Brachyury; two TCF sites in a 500 bp Brachyury promoter bind LEF-1/beta-catenin and mediate beta-catenin-dependent transactivation. [mouse embryonic stem cells] & Arnold et al. 2000 (PMID 10704849); Lam et al. 2014 (PMID 24357672) \\
NODAL & TBXT & $+$ & In a GFP-Bry/CD4-Foxa2 dual-reporter ESC line, Wnt and TGF-beta/Nodal/Activin signalling are both required to generate the Bry$+$ primitive-streak population; Activin dose sets posterior versus anterior streak fate. [mouse embryonic stem cells] & Gadue et al. 2006 (PMID 17077151); Sumi et al. 2008 (PMID 18667462) \\
CTNNB1 & EOMES & $+$ & WNT priming of hESCs works by inducing expression of the SMAD2 cofactor EOMES (not by changing SMAD2 binding); EOMES expression alone can replace WNT upstream of Activin-driven mesendoderm differentiation. [human embryonic stem cells] & Yoney et al. 2022 (PMID 35815787); Tsaytler et al. 2023 (PMID 37082965) \\
NODAL & EOMES & $+$ & Bmp4 upregulates Nodal; pSmad2/3 (the Nodal/Activin effectors), together with pSmad1/5-Tcf3, activate mesoderm enhancers and Eomes during cardiac mesoderm specification. Single supporting paper found; in hESCs Yoney 2022 (PMID 35815787) finds WNT priming, not Activin alone, is what induces EOMES. [mouse embryonic stem cells (cardiac mesoderm differentiation)] & Tsaytler et al. 2023 (PMID 37082965) \\
CTNNB1 & MIXL1 & $+$ & CHIR99021 (GSK3 inhibition, beta-catenin stabilisation) induces BRACHYURY$+$MIXL1$+$ mesendoderm in hPSCs with \textasciitilde{}100\% efficiency. [human ES and iPS cells] & Lam et al. 2014 (PMID 24357672); Magro-Lopez et al. 2024 (PMID 38887514) \\
NODAL & MIXL1 & $+$ & Nodal receptors induce Smad4-Smad2/3 and TRIM33-Smad2/3 complexes that bind the promoters of the mesendoderm regulators Gsc and Mixl1 (via H3K9me3/H3K18ac), opening them for Pol II recruitment and activation. Note: Izzi 2007 (PMID 17568773) reports Foxh1-Gsc negative feedback on Mixl1. [mouse (and human) embryonic stem cells] & Xi et al. 2011 (PMID 22196728); Hart et al. 2005 (PMID 15982639) \\
BMP4 & SMAD1 & $+$ & BMP4 treatment of H1 hESC embryoid bodies increases phosphorylation of Smad1/5/8 and nuclear localisation of phospho-Smad1/5/8 and Smad4, and promotes cardiomyocyte induction; Noggin opposes it. [human embryonic stem cells (H1 embryoid bodies)] & Takei et al. 2009 (PMID 19363129); Yook et al. 2011 (PMID 21208046) \\
TBXT & MESP1 & $+$ & Brachyury(T) binds a T-responsive element in the 3.4 kb proximal MesP1 promoter (EMSA, ChIP) and activates it in reporter assays; shRNA loss of T sharply reduces MesP1 in differentiating ESCs and MesP1 mRNA is largely lost in T knockout embryos. [mouse ESC differentiation $+$ mouse embryos] & David et al. 2011 (PMID 21632880) \\
EOMES & MESP1 & $+$ & Eomes marks the earliest cardiac mesoderm in the primitive streak and directly activates Mesp1; Mesp1 and downstream cardiac genes are absent in Eomes-null embryoid bodies. [mouse embryos (gastrulation) $+$ mouse ESC embryoid bodies] & Costello et al. 2011 (PMID 21822279); van den Ameele et al. 2012 (PMID 22402664) \\
MESP1 & KDR & $+$ & Inducible CRISPRi knock-down of MESP1 decreased KDR (and CD31/CD34) while leaving BRACHYURY unaffected. [human iPSC differentiation (mesoderm -$>$ vascular progenitor)] & Eskildsen et al. 2019 (PMID 30389344); Lescroart et al. 2018 (PMID 29371425) \\
MESP1 & PDGFRA & $+$ & Mesp1 induction produces PDGFRA$+$ cells within 6 h; Mesp1 ChIP at Pdgfra supports PDGFRA (but not Flk-1) as a potential direct Mesp1 target; the second mesoderm wave responds to Mesp1 by becoming PDGFRA$+$ cardiac precursors. [mouse ESC differentiation (dox-inducible Mesp1)] & Chan et al. 2013 (PMID 23642367); Lescroart et al. 2018 (PMID 29371425) \\
MESP1 & HAND1 & $+$ & Dox-induced Mesp1 induced Gata4, Gata6, Hand1, Hand2, Mef2c, Tbx5 and Tbx20, and expression was maintained $\geq$8 days after dox removal (full text, Fig. 6C). [mouse ESC differentiation (A2lox dox-inducible Mesp1, $+$/- DKK1)] & Lindsley et al. 2008 (PMID 18593559); Lescroart et al. 2018 (PMID 29371425) \\
MESP1 & HAND2 & $+$ & Mesp1 overexpression further increased Hand2 (with Myocardin and Nkx2-5) in CXCR4$+$/PDGFRA$+$/FLK1$+$ progenitors, dominant-repressor EN-Mesp1 down-regulated these TFs, and Hand2 is listed as also up-regulated after Mesp1 gain of function (full text, Fig. 5E-G, Table I). [mouse ESC differentiation (dox-inducible Mesp1 and EN-Mesp1)] & Bondue et al. 2011 (PMID 21383076); Lindsley et al. 2008 (PMID 18593559) \\
MESP1 & NKX2-5 & $+$ & Mesp1 induced Nkx2-5 strongly in DKK1-treated cultures (RT-PCR, microarray, western). BUT the cardiac Nkx2.5 enhancer was not activated by Mesp1 ($+$/-E47) in 293T reporter assays, suggesting the induction is indirect. [mouse ESC differentiation (A2lox dox-inducible Mesp1)] & Lindsley et al. 2008 (PMID 18593559); Bondue et al. 2011 (PMID 21383076) \\
SMAD1 & NKX2-5 & $+$ & A conserved cardiac-specific Nkx2-5 enhancer has multiple Smad sites; a single Smad site is required for enhancer activity in vivo at early and late heart stages, so Nkx2-5 is a direct Smad target. [mouse transgenic embryos (enhancer mutagenesis)] & Lien et al. 2002 (PMID 11944935); Brown et al. 2004 (PMID 14662776) \\
MESP1 & GATA4 & $+$ & Genome-wide ChIP-seq of endogenous MESP1: MESP1 binds E-box variants and activates mesendoderm/cardiac modulators including Gata4. [mouse ESC differentiation (MESP1 ChIP-seq $+$ transcriptome)] & Soibam et al. 2015 (PMID 26205879); Lescroart et al. 2018 (PMID 29371425) \\
NKX2-5 & GATA4 & $+$ & Antisense knockdown of NKX2-5 decreased GATA4; NKX2-5 binds NKEs in the GATA4 promoter (ChIP/EMSA), and mutating them abolished NKX2-5-dependent GATA4 up-regulation in luciferase assays. [human fetal ventricular cardiomyocytes ($+$ mouse)] & Riazi et al. 2009 (PMID 19479054) \\
SMAD1 & GATA4 & $+$ & The Gata4 lateral-mesoderm enhancer needs BMP4: Noggin attenuates it and it is inactive in Bmp4-null embryos. However, it is directly bound by FOXF1 and GATA4, not by SMADs, so BMP -$>$ Gata4 is shown only at the pathway level. [mouse transgenic embryos] & Rojas et al. 2005 (PMID 15987774); Schlange et al. 2000 (PMID 10704850) \\
MESP1 & TBX5 & $+$ & Tbx5 was among the cardiac TFs induced by dox-induced Mesp1 and maintained $\geq$8 days after dox removal (full text, Fig. 6C). [mouse ESC differentiation (A2lox dox-inducible Mesp1)] & Lindsley et al. 2008 (PMID 18593559); Chan et al. 2013 (PMID 23642367) \\
ISL1 & MEF2C & $+$ & A conserved Mef2c anterior-heart-field enhancer has two ISL1 sites that ISL1 binds specifically; these sites are essential for enhancer activity in transgenic embryos, making Mef2c the first direct ISL1 target in the AHF. [mouse transgenic embryos (BAC/enhancer analysis, EMSA)] & Dodou et al. 2004 (PMID 15253934) \\
GATA4 & MEF2C & $+$ & The same Mef2c AHF enhancer has two GATA sites efficiently bound by GATA4, and both are completely required for enhancer function in vivo. [mouse transgenic embryos (BAC/enhancer analysis, EMSA)] & Dodou et al. 2004 (PMID 15253934) \\
MESP1 & MYOCD & $+$ & Myocd was induced 74-fold by Mesp1 in DKK1-treated cultures within 24 h, and dominant-negative Myocd blocked Mesp1-induced cardiomyocyte/smooth-muscle differentiation. BUT a cardiac Myocd enhancer was not activated by Mesp1 in 293T reporter assays. [mouse ESC differentiation (A2lox dox-inducible Mesp1)] & Lindsley et al. 2008 (PMID 18593559); Bondue et al. 2011 (PMID 21383076) \\
NKX2-5 & MYOCD & $+$ & Myocardin (and myocardin A) is markedly downregulated in Nkx2.5-null E8.5 hearts, and Nkx2.5 transactivates the myocardin promoter in co-transfection assays. [mouse embryos (Nkx2.5 knockout) $+$ P19CL6 / transfection] & Ueyama et al. 2003 (PMID 14645532) \\
MEF2C & TNNT2 & $+$ & Deletion analysis of the rat cardiac troponin T promoter: a 41-bp fragment containing a MEF-2-like motif is essential for minimal cardiac-specific expression in neonatal cardiomyocytes (CAT reporter, footprinting, gel shift). [rat neonatal cardiomyocytes / cardiac fibroblasts (transfection)] & Wang et al. 1994 (PMID 7982978); Azakie et al. 2005 (PMID 16049055) \\
MEF2C & ACTC1 & $+$ & In ES-derived cardiomyocytes expressing mutant MLC2v, Mef2c fails to translocate to the nucleus and alpha-actin, MLC2a and MLC2v mRNAs drop; restoring Mef2c nuclear import (active CaMKII or ionomycin) restores sarcomeric mRNAs. [mouse ES cell-derived cardiomyocytes] & Grey et al. 2005 (PMID 15829506); Lemonnier et al. 2004 (PMID 15491989) \\
MYOCD & MYH6 & $+$ & Myocardin over-expression in human iPSC-derived mesenchymal stem cells induced alpha-MHC (plus GATA4, alpha-actinin, cardiac MHC) but not cTnT, beta-MHC or MLC2v. [human iPSC-derived MSCs, viral gain-of-function] & Zhang et al. 2014 (PMID 24744906); Singh et al. 2016 (PMID 27930352) \\
MEF2C & MYH7 & $+$ & MEF2C siRNA (like miR-214-3p mimic, which targets MEF2C) inhibited Ang II-induced cell enlargement and ANP and beta-MHC protein expression in cardiomyocytes. [mouse neonatal cardiomyocytes] & Tang et al. 2016 (PMID 27796324); Meissner et al. 2007 (PMID 17111365) \\
CER1 & NODAL & $-$ & Constitutive overexpression of the Nodal inhibitor truncated Cerberus (Cerb-S) or Lefty in hESCs blocks Nodal-dependent mesendoderm (no SOX17$+$ endoderm, no beating cardiomyocytes) and promotes neuroectoderm, matching SB431542. [human embryonic stem cells] & Smith et al. 2007 (PMID 18022151); Perea-Gomez et al. 2002 (PMID 12431380) \\
DKK1 & CTNNB1 & $-$ & Knocking out the secreted WNT inhibitors in a hESC micropattern primitive-streak model shows DKK1 alone controls the extent and duration of WNT-driven patterning (EMT wave). [human embryonic stem cells (micropattern gastruloids)] & Martyn et al. 2019 (PMID 30814117); Mao et al. 2001 (PMID 11357136) \\
CER1 & SMAD1 & $-$ & Endoderm-derived Cer1 acts as a dual Nodal/BMP antagonist in ESC cardiogenesis; the defect caused by Cer1 siRNA is rescued by combined BMP-receptor (dorsomorphin) and Nodal-receptor (SB431542) inhibitors. Functional/epistatic support only; SMAD1 activity not directly measured. [mouse embryonic stem cells (some hESC follow-up)] & Cai et al. 2013 (PMID 24186978); Belo et al. 2000 (PMID 10748465) \\
NKX2-5 & ISL1 & $-$ & Nkx2-5 binds an Isl1 enhancer and represses its activity; Nkx2-5 overexpression inhibits Isl1 in ESC-derived precursors, and embryos lacking Nkx2-5 in the Isl1$+$ lineage fail to downregulate Isl1 in heart-tube cardiomyocytes. [mouse ESC $+$ mouse embryos (conditional KO) $+$ Xenopus] & Dorn et al. 2015 (PMID 25524439); Watanabe et al. 2012 (PMID 23093675) \\
\end{longtable}

\begin{longtable}{@{}
  L{0.135\grnwidth}
  L{0.135\grnwidth}
  >{\centering\arraybackslash}p{0.06\grnwidth}
  L{0.44\grnwidth}
  L{0.23\grnwidth}
@{}}
\caption{Regulatory edges of the mechanistic model, WOT-MEF
(fibroblast reprogramming). Multiple regulators listed in one row
form a summed Hill input in the model.}
\label{tab:grn_mef}\\

\toprule
Regulator & Target & Sign & Experimental evidence & Reference \\
\midrule
\endfirsthead

\toprule
Regulator & Target & Sign & Experimental evidence & Reference \\
\midrule
\endhead

\bottomrule
\endfoot

Pou5f1, Sox2, Klf4, Myc
& Cbfa2t3
& $+$
& OSKM binding at the Cbfa2t3 promoter detected by ChIP-seq.
[mouse fibroblast reprogramming]
& Papathanasiou et al. 2020 (PMID 33034061) \\

Gli2
& Cbfa2t3
& $+$
& Network reconstruction and shRNA knockdown support the
Cbfa2t3--Gli2--Tfap4 regulatory loop.
[mouse fibroblast reprogramming]
& Papathanasiou et al. 2020 (PMID 33034061) \\

Pou5f1, Sox2, Klf4, Myc
& Ovol1
& $+$
& Promoter-enriched OSKM binding detected by ChIP-seq.
[mouse fibroblast reprogramming]
& Papathanasiou et al. 2020 (PMID 33034061) \\

Tfap4
& Ovol1
& $+$
& Regulatory relationship supported by network reconstruction
and shRNA knockdown.
[mouse fibroblast reprogramming]
& Papathanasiou et al. 2020 (PMID 33034061) \\

Pou5f1, Sox2, Klf4, Myc
& Nanog
& $+$
& OSKM binding at the upstream Nanog enhancer detected by
18 h during MEF reprogramming. Oct4/Sox2 promoter binding
and activation are supported by ChIP, EMSA, mutagenesis and
RNAi; Klf4 regulation is supported by ChIP-chip and RNAi.
[mouse fibroblast reprogramming; mouse ESCs]
& Papathanasiou et al. 2020 (PMID 33034061);
Rodda et al. 2005 (PMID 15860457);
Jiang et al. 2008 (PMID 18264089) \\

Tfap4
& Nanog
& $+$
& Tfap4 overexpression increases Nanog expression.
[mouse fibroblast reprogramming]
& Papathanasiou et al. 2020 (PMID 33034061) \\

Irf6, Ovol1
& Nanog
& $+$
& Network reconstruction and knockdown support the
Irf6--Ovol1--Nanog regulatory loop.
[mouse fibroblast reprogramming]
& Papathanasiou et al. 2020 (PMID 33034061) \\

Cdx2
& Nanog
& $-$
& Nanog--Cdx2 mutual repression supported by ChIP,
overexpression, knockdown and knockout experiments.
[mouse ESCs]
& Chen et al. 2009 (PMID 19564890) \\

Klf4, Myc
& Tfap4
& $+$
& Binding detected by ChIP-seq during reprogramming.
[mouse fibroblast reprogramming]
& Papathanasiou et al. 2020 (PMID 33034061) \\

Gli2
& Tfap4
& $+$
& Network reconstruction and knockdown support the
Cbfa2t3--Gli2--Tfap4 regulatory loop.
[mouse fibroblast reprogramming]
& Papathanasiou et al. 2020 (PMID 33034061) \\

Myc
& Taf1c
& $+$
& Binding detected by ChIP-seq during reprogramming.
[mouse fibroblast reprogramming]
& Papathanasiou et al. 2020 (PMID 33034061) \\

Tfap4
& Irf6
& $+$
& Regulatory relationship supported by network reconstruction
and shRNA knockdown.
[mouse fibroblast reprogramming]
& Papathanasiou et al. 2020 (PMID 33034061) \\

Ovol1
& Irf6
& $+$
& The Irf6--Ovol1 regulatory relationship is supported by
network reconstruction and knockdown.
[mouse fibroblast reprogramming]
& Papathanasiou et al. 2020 (PMID 33034061) \\

Cbfa2t3
& Gli2
& $+$
& Network reconstruction and knockdown support the
Cbfa2t3--Gli2--Tfap4 regulatory loop.
[mouse fibroblast reprogramming]
& Papathanasiou et al. 2020 (PMID 33034061) \\

Tfap4
& Gli2
& $+$
& Network reconstruction and knockdown support the
Cbfa2t3--Gli2--Tfap4 regulatory loop.
[mouse fibroblast reprogramming]
& Papathanasiou et al. 2020 (PMID 33034061) \\

Sox2, Pou5f1
& Snai1
& $-$
& Repression supported by ChIP and expression analysis
during reprogramming.
[mouse fibroblast reprogramming]
& Li et al. 2010 (PMID 20621050) \\

Snai1
& Snai1
& $-$
& Snail binds and represses its own promoter,
supported by ChIP and reporter assays.
[EMT cell lines]
& Peir\'{o} et al. 2006 (PMID 16617148) \\

Snai1
& Zeb1
& $+$
& Snail induces Zeb1 during TGF-$\beta$-associated EMT.
[mammary epithelial cells]
& Dave et al. 2011 (PMID 21317430) \\

Snai1
& Zeb2
& $+$
& Snail increases Zeb2 expression through
post-transcriptional regulation.
[colon cancer cells]
& Beltran et al. 2008 (PMID 18347095) \\

Klf4
& Cdh1
& $+$
& Klf4 activates Cdh1 during reprogramming.
[mouse fibroblast reprogramming]
& Li et al. 2010 (PMID 20621050) \\

Snai1, Snai2, Zeb2
& Cdh1
& $-$
& E-box binding and repression of the E-cadherin promoter.
[carcinoma and EMT cell lines]
& Villarejo et al. 2014 (PMID 24297167);
Comijn et al. 2001 (PMID 11430829) \\

Tfcp2l1
& Esrrb
& $+$
& TFCP2L1 binds and activates the Esrrb promoter,
supported by ChIP, reporter assays and overexpression.
[mouse ESCs]
& Wang X et al. 2019 (PMID 30782842) \\

Elf5
& Cdx2
& $+$
& DNA-methylation-dependent Elf5--Cdx2 positive feedback
supported by methylation screening and functional rescue.
[mouse trophoblast and embryonic stem cells]
& Ng et al. 2008 (PMID 18836439) \\

Cdx2
& Elf5
& $+$
& Positive regulation within the Elf5--Cdx2 feedback loop.
[mouse trophoblast and embryonic stem cells]
& Ng et al. 2008 (PMID 18836439) \\

Nanog
& Cdx2
& $-$
& Nanog--Cdx2 mutual repression supported by ChIP,
overexpression, knockdown and knockout experiments.
[mouse ESCs]
& Chen et al. 2009 (PMID 19564890) \\

\end{longtable}

\begin{longtable}{@{}
  L{0.135\grnwidth}
  L{0.135\grnwidth}
  >{\centering\arraybackslash}p{0.06\grnwidth}
  L{0.44\grnwidth}
  L{0.23\grnwidth}
@{}}
\caption{Regulatory edges of the mechanistic model, SC-islet
(hESC $\rightarrow$ pancreatic endocrine).
Notch signalling is modelled as a time-dependent input
switched off by the $\gamma$-secretase inhibitor XXI
in the Stage-5 medium.}
\label{tab:grn_islet}\\

\toprule
Regulator & Target & Sign & Experimental evidence & Reference \\
\midrule
\endfirsthead

\toprule
Regulator & Target & Sign & Experimental evidence & Reference \\
\midrule
\endhead

\bottomrule
\endfoot

Notch signalling
& HES1
& $+$
& Notch signalling induces Hes1 in pancreatic progenitors.
In the differentiation protocol, Notch is inhibited by XXI
in the Stage-5 medium.
[mouse pancreatic progenitors; human differentiation protocol]
& Shih et al. 2012 (PMID 22675211) \\

Notch signalling
& SOX9
& $+$
& Notch signalling induces Sox9 in pancreatic progenitors.
[mouse pancreatic progenitors]
& Shih et al. 2012 (PMID 22675211) \\

SOX9
& NEUROG3
& $+$
& Sox9 cell-autonomously activates Ngn3,
supported by genetic experiments.
[mouse pancreas]
& Shih et al. 2012 (PMID 22675211) \\

HES1
& NEUROG3
& $-$
& Hes1 represses Ngn3,
supported by genetic experiments.
[mouse pancreas]
& Shih et al. 2012 (PMID 22675211) \\

NEUROG3
& SOX9
& $-$
& Ngn3 cell-autonomously represses Sox9,
supported by genetic experiments.
[mouse pancreas]
& Shih et al. 2012 (PMID 22675211) \\

NEUROG3
& NEUROG3
& $+$
& NEUROG3 occupancy at its own locus detected by CUT\&RUN.
[hiPSC-derived endocrine progenitors]
& Schreiber et al. 2021 (PMID 34352411) \\

NEUROG3
& NEUROD1
& $+$
& NEUROG3 binding detected by CUT\&RUN.
Human NEUROG3 mutants fail to bind an E-box in the
NEUROD1 promoter and activate transcription.
[hiPSC-derived endocrine progenitors; human NEUROG3 mutant assays]
& Schreiber et al. 2021 (PMID 34352411);
Wang J et al. 2006 (PMID 16855267) \\

NEUROG3
& PAX4
& $+$
& Direct NEUROG3 binding detected by CUT\&RUN.
[hiPSC-derived endocrine progenitors]
& Schreiber et al. 2021 (PMID 34352411) \\

NEUROG3
& NKX2-2
& $+$
& Direct NEUROG3 binding detected by CUT\&RUN.
[hiPSC-derived endocrine progenitors]
& Schreiber et al. 2021 (PMID 34352411) \\

NEUROG3
& CHGA, SLC30A8, PCSK1
& $+$
& Direct NEUROG3 binding at secretory-programme genes
detected by CUT\&RUN.
[hiPSC-derived endocrine progenitors]
& Schreiber et al. 2021 (PMID 34352411) \\

NEUROG3
& RFX6
& $+$
& Rfx6 expression depends on Ngn3, supported by
Ngn3-null mice and profiling of Ngn3$+$ progenitors;
Rfx6 acts downstream of Neurog3.
[mouse pancreas]
& Soyer et al. 2010 (PMID 20040487);
Smith et al. 2010 (PMID 20148032) \\

ARX
& PAX4
& $-$
& Pax4 transcripts accumulate in Arx-null pancreas.
Arx--Pax4 mutual repression is conserved
in mouse and zebrafish.
[mouse and zebrafish pancreas]
& Collombat et al. 2003 (PMID 14561778);
Djiotsa et al. 2012 (PMID 23244389) \\

PAX4
& ARX
& $-$
& Arx transcripts accumulate in Pax4-null pancreas.
Arx--Pax4 mutual repression is conserved
in mouse and zebrafish.
[mouse and zebrafish pancreas]
& Collombat et al. 2003 (PMID 14561778);
Djiotsa et al. 2012 (PMID 23244389) \\

NKX2-2
& ARX
& $-$
& Arx transcription increases in Nkx2.2-deficient pancreas,
supported by genetic experiments.
[mouse pancreas]
& Kordowich et al. 2011 (PMID 21880149) \\

PTF1A
& NKX6-1
& $-$
& Ptf1a--Nkx6 cross-repression supported by
genetic loss- and gain-of-function experiments.
[mouse pancreas]
& Schaffer et al. 2010 (PMID 20627083) \\

NKX6-1
& PTF1A
& $-$
& Nkx6 factors repress the acinar programme,
including Ptf1a, supported by genetic
loss- and gain-of-function experiments.
[mouse pancreas]
& Schaffer et al. 2010 (PMID 20627083) \\

NKX2-2, CDX2
& LMX1A
& $+$
& Mouse genetics places Lmx1a downstream of Nkx2.2
in the enterochromaffin lineage.
CDX2 regulation of enterochromaffin-like cells is inferred
from single-cell multiome analysis.
[mouse enterochromaffin lineage; hPSC-derived islets]
& Gross et al. 2016 (PMID 27287799);
Zhu et al. 2023 (PMID 37040771) \\

LMX1A
& TPH1
& $+$
& Lmx1a-deficient mice show reduced expression of Tph1,
which encodes the rate-limiting enzyme in serotonin synthesis.
[mouse]
& Gross et al. 2016 (PMID 27287799) \\

ARX
& GCG
& $+$
& Arx is required for the development of
glucagon-producing $\alpha$ cells,
supported by Arx-knockout experiments.
[mouse pancreas]
& Collombat et al. 2003 (PMID 14561778) \\

\end{longtable}

\endgroup

For each activating interaction $j\rightarrow g$, the half-saturation
constant is determined from the training expression scale of the corresponding
upstream regulator(s). Regulatory inputs are incorporated through the production functions described in Appendix~\ref{app:regulatory_burst}.


For WOT-MEF, the regulatory prior additionally includes the exogenous OSKM
input during the Dox window and a state-dependent endogenous pluripotency
component after Dox withdrawal. The SC-islet network includes the
Notch--\textit{HES1}--\textit{SOX9}--\textit{NEUROG3} regulatory module and
downstream endocrine regulators. Dataset-specific protocol inputs affect only
the explicitly designated regulatory or developmental transitions above.

\clearpage

\section{Conditional Generator Implementation}
\label{app:generator}

This appendix provides implementation details for the two conditional models
introduced in Section~\ref{sec:generator}: the joint occurrence model
$p_\theta(\vb\mid\vz)$ and the positive-magnitude model
$p_\psi(\va\mid\vb,\vz)$.
The generator models $G_r=2000$ downstream genes disjoint from the mechanistic
core-gene set.
Both models are conditioned on the structured state $\vz=(\vx,s)$ and receive
no explicit biological-time or day variable; temporal information therefore
enters the generator only through the mechanistically extrapolated condition.

\subsection{Joint Occurrence Diffusion}
\label{app:occ_diffusion}

\paragraph{Forward process.}
The occurrence model operates jointly on the complete binary vector
$\vb\in\{0,1\}^{G_r}$.
We use the binary corruption process in \eqref{eq:occ_forward} with
$K=50$ diffusion steps and a cosine schedule
\begin{equation}
    \bar\alpha_k
    =
    \frac{f(k)}{f(0)},
    \qquad
    f(k)
    =
    \cos^2\!\left[
        \frac{k/K+\varsigma}{1+\varsigma}
        \frac{\pi}{2}
    \right],
    \qquad
    \varsigma=0.008,
    \qquad
    k=0,\ldots,K.
    \label{eq:occ_cosine_schedule}
\end{equation}
Thus, $\bar\alpha_0=1$ and $\bar\alpha_K\approx0$.
For each gene $g$, the corresponding corrupted-state marginal is
\begin{equation}
    p\!\left(
        b_g^{(k)}=1
        \mid b_g^{(0)}
    \right)
    =
    \bar\alpha_k b_g^{(0)}
    +
    \frac{1-\bar\alpha_k}{2}.
    \label{eq:occ_marginal}
\end{equation}

\paragraph{Conditional denoiser.}
The denoiser receives the corrupted occurrence vector, diffusion-step
embedding, developmental-state embedding, and core-gene expression:
\begin{equation}
    \boldsymbol{\ell}_\theta^{(k)}
    =
    \operatorname{MLP}_\theta
    \left(
        [
        \vb^{(k)},
        \operatorname{emb}_{\mathrm{sin}}(k),
        \operatorname{emb}_{\mathrm{state}}(s),
        \vx
        ]
    \right),
    \qquad
    \widehat{\vp}_0^{(k)}
    =
    \sigma\!\left(\boldsymbol{\ell}_\theta^{(k)}\right).
    \label{eq:occ_arch}
\end{equation}
Here
$\widehat{\vp}_0^{(k)}\in[0,1]^{G_r}$
denotes the predicted probabilities of the clean occurrence mask
$\vb^{(0)}$.
The MLP has three hidden layers of width $256$ with GELU activations,
a 32-dimensional diffusion-step embedding, and a 16-dimensional
developmental-state embedding.
Its $G_r$ output logits jointly predict the clean occurrence pattern.

During training, $k$ is sampled uniformly from
$\{1,\ldots,K\}$ and the clean mask $\vb^{(0)}$ is corrupted according to
\eqref{eq:occ_forward}.
The model is optimized using the binary cross-entropy objective in
\eqref{eq:occ_loss}.
We use Adam with an initial learning rate of $2\times10^{-3}$, cosine
annealing, batch size $4096$, and $6\times10^4$ optimization steps.


\paragraph{Reverse sampling.}
Generation starts from the terminal binary reference distribution
\begin{equation}
    \vb^{(K)}
    \sim
    \operatorname{Bernoulli}(1/2)^{\otimes G_r}.
    \label{eq:occ_init}
\end{equation}
For $k=K,\ldots,1$, the denoiser predicts the clean-state probabilities
$\widehat{\vp}_0^{(k)}$. For each coordinate $g$ and
$c\in\{0,1\}$, define
\begin{equation}
    m_c^{(k-1)}
    =
    \bar\alpha_{k-1}c
    +
    \frac{1-\bar\alpha_{k-1}}{2},
\end{equation}
and compute the exact forward-process posterior
\begin{equation}
    q_{g,c}^{(k-1)}
    =
    \frac{
        q_k(b_g^{(k)}\mid 1)\,m_c^{(k-1)}
    }{
        q_k(b_g^{(k)}\mid 1)\,m_c^{(k-1)}
        +
        q_k(b_g^{(k)}\mid 0)\,[1-m_c^{(k-1)}]
    },
    \label{eq:occ_posterior}
\end{equation}
where
\begin{equation}
    q_k(y\mid r)
    =
    \alpha_k\mathbf{1}[y=r]
    +
    \frac{1-\alpha_k}{2}.
\end{equation}
The reverse probability is
\begin{equation}
    \pi_g^{(k-1)}
    =
    \widehat p_{0,g}^{(k)}q_{g,1}^{(k-1)}
    +
    \left(1-\widehat p_{0,g}^{(k)}\right)q_{g,0}^{(k-1)},
    \label{eq:occ_reverse_prob}
\end{equation}
from which
\begin{equation}
    b_g^{(k-1)}
    \sim
    \operatorname{Bernoulli}\!\left(\pi_g^{(k-1)}\right).
    \label{eq:occ_reverse}
\end{equation}
The final sample $\vb=\vb^{(0)}$ is supplied to the positive-magnitude model.

\subsection{Positive-Only Normalization}
\label{app:positive_normalization}

Positive-expression magnitudes are normalized separately from occurrence.
For each downstream gene $g$, let $\mu_{+,g}$ and $\sigma_{+,g}$ denote the
mean and standard deviation of $\log(1+a_g)$ computed using positive training
entries only.
For an active coordinate ($b_g=1$), the normalized magnitude is
\begin{equation}
    \widetilde a_g
    =
    \frac{
        \log(1+a_g)-\mu_{+,g}
    }{
        \sigma_{+,g}
    }.
    \label{eq:positive_standardization}
\end{equation}
Zero-expression entries are excluded from both the normalization statistics
and the magnitude loss. For inactive coordinates ($b_g=0$), for which no
positive magnitude is defined, we set the flow target to the placeholder value
$\tilde a_{1,g}=0$.

The inverse transformation for active coordinates is
\begin{equation}
a_g =
\max\left\{
0,\,
\exp(\sigma_{+,g}\tilde a_g+\mu_{+,g})-1
\right\},
\qquad b_g=1.
\label{eq:app_inverse_transform}
\end{equation}
The nonnegativity projection prevents numerical flow trajectories outside the
positive-expression support from producing negative expression values.
The complete downstream expression vector is reconstructed as $r=b\odot a$,
so inactive coordinates are deterministically zero.

\subsection{Conditional Positive-Magnitude Flow}
\label{app:magnitude_flow}

\paragraph{Velocity-field architecture.}
Conditioned on the sampled occurrence mask $\vb$ and structured state
$\vz=(\vx,s)$, the vector field receives the current normalized magnitude,
flow-time embedding, occurrence mask, developmental-state embedding, and
core-gene expression:
\begin{equation}
    \vv_\psi
    \left(
        \widetilde{\va}_\tau,\tau;\vb,\vz
    \right)
    =
    \operatorname{MLP}_\psi
    \left(
        [
        \widetilde{\va}_\tau,
        \vb,
        \operatorname{emb}_{\mathrm{sin}}(\tau),
        \operatorname{emb}_{\mathrm{state}}(s),
        \vx
        ]
    \right).
    \label{eq:flow_arch}
\end{equation}
The network has three hidden layers of width $512$ with SiLU activations,
a 32-dimensional flow-time embedding, and a 16-dimensional
developmental-state embedding.
Providing the complete occurrence mask $\vb$ allows the vector field to model
dependencies between positive-expression magnitudes and the joint occurrence
pattern in addition to the structured mechanistic condition.

\paragraph{Training.}
Let $\widetilde{\va}_1$ denote the normalized positive-expression vector
obtained from the training data using
\eqref{eq:positive_standardization}.
We sample
$\widetilde{\va}_0\sim\mathcal N(\mathbf 0,\mathbf I)$ and
$\tau\sim\operatorname{Unif}[0,1]$, and construct the linear probability path
\begin{equation}
    \widetilde{\va}_\tau
    =
    (1-\tau)\widetilde{\va}_0
    +
    \tau\widetilde{\va}_1.
    \label{eq:app_flow_path}
\end{equation}
The Gaussian source is sampled over all coordinates without masking.
Consequently, for an inactive coordinate ($b_g=0$), whose target is
$\tilde a_{1,g}=0$, the interpolation path reduces to
\begin{equation}
\tilde a_{\tau,g}=(1-\tau)\tilde a_{0,g},
\qquad b_g=0.
\end{equation}
Thus, inactive coordinates contain linearly decaying Gaussian noise rather
than being fixed at zero along the flow path. The complete occurrence mask
$b$ is provided explicitly to the vector field, allowing it to distinguish
active from inactive coordinates.
The vector field is trained with the masked flow-matching objective in
\eqref{eq:flow_matching_loss}, whose target velocity is
$\widetilde{\va}_1-\widetilde{\va}_0$.
Only coordinates active in $\vb$ contribute to the loss.
We use Adam with an initial learning rate of $2\times10^{-4}$, cosine
annealing, batch size $2048$, and $3\times10^4$ optimization steps.

\paragraph{Sampling and inverse transformation.}
At inference, we initialize
$\widetilde{\va}_0\sim\mathcal N(\mathbf 0,\mathbf I)$ and integrate the flow
ODE in \eqref{eq:flow_ode} from $\tau=0$ to $1$ using 50 uniform Euler steps:
\begin{equation}
    \widetilde{\va}_{\tau+\Delta\tau}
    =
    \widetilde{\va}_{\tau}
    +
    \Delta\tau\,
    \vv_\psi
    \left(
        \widetilde{\va}_{\tau},
        \tau;
        \vb,\vz
    \right),
    \qquad
    \Delta\tau=\frac{1}{50}.
    \label{eq:flow_euler}
\end{equation}
The resulting endpoint $\tilde a_1$ is transformed gene-wise to the original
expression scale using equation~\ref{eq:app_inverse_transform}, yielding $a$. All coordinates are
integrated during sampling; inactive coordinates are neither clamped nor
re-noised during the flow and are discarded only in the final reconstruction
$r=b\odot a$.

\subsection{Sequential Training}
\label{app:sequential_training}

The occurrence diffusion is trained first,
\begin{equation}
    \theta^\star
    =
    \arg\min_\theta
    \mathcal L_{\mathrm{occ}}(\theta),
\end{equation}
and is subsequently frozen while the positive-magnitude flow is optimized.
Thus, gradients from the flow-matching objective do not update the occurrence
model.
When $\lambda_{\rm OT}>0$, the optional transport objective is applied only
during magnitude-flow training after the occurrence model has been frozen.
Its implementation is described in
Appendix~\ref{app:transport_details}.

\clearpage
\section{Transport-Regularization Implementation}
\label{app:transport_details}

The headline MeCoGen configuration uses
$\lambda_{\mathrm{OT}}=0$.
Transport-regularized MeCoGen-OT variants are evaluated only to study how explicit
population-level transport alignment interacts with stochastic distributional
fidelity.

For an OT-regularized update, occurrence masks are sampled from the frozen
occurrence model.
The magnitude flow then generates downstream expression, and the resulting
population representation is formed by concatenating the structured core and
downstream blocks,
\begin{equation}
    \widehat{\vy}
    =
    [\vx,\widehat{\vr}].
\end{equation}
For generated and observed training mini-populations,
\begin{equation}
    \widehat{\mu}
    =
    \frac{1}{N}
    \sum_{i=1}^{N}
    \delta_{\widehat{\vy}_i},
    \qquad
    \mu
    =
    \frac{1}{M}
    \sum_{j=1}^{M}
    \delta_{\vy_j},
\end{equation}
we compute the $p=2$ entropically regularized Sinkhorn discrepancy used in
\eqref{eq:ot_loss}.

The implementation uses Sinkhorn blur $0.05$ and scaling $0.5$.
To reduce the cost of differentiating through population generation, the
OT-training branch integrates the magnitude flow using $10$ differentiable
Euler steps.
Gradients are propagated through this integration to the magnitude network
while the occurrence network remains frozen.
Standard generation and evaluation use the $50$-step integration described in
Appendix~\ref{app:magnitude_flow}.

When
\begin{equation}
    \lambda_{\mathrm{OT}}=0,
\end{equation}
the transport branch is skipped entirely.
For the MeCoGen-OT sensitivity analysis, we evaluate
\begin{equation}
    \lambda_{\mathrm{OT}}
    \in
    \left\{
        0,\,
        10^{-3},\,
        10^{-2},\,
        10^{-1}
    \right\}.
\end{equation}
No held-out future population is used in the transport objective; both the
generated and reference populations used for this regularizer correspond only
to the training window.

\clearpage

\section{Post-Mechanistic Calibration}
\label{app:mechanism_calibration}

The mechanistic simulator (M0) produces a future population of core-gene
expression vectors and developmental states while accounting for differential
population expansion and depletion.
Before this population is used to condition the transcriptome generator, MeCoGen applies one
training-calibrated refinement, M3, which calibrates gene-wise occurrence and expression marginals.
The complete interface is
\begin{equation}
\mathrm{M0} \rightarrow \text{growth-adjusted resampling} \rightarrow \mathrm{M3} \rightarrow z = (x^{\mathrm{M3}}, s).
\end{equation}
For every forecasting split, M0 and M3 use only cells within the corresponding training window; no held-out
future population is used for mechanistic fitting or calibration.

Throughout this section,
$\vx_i=(x_{i1},\ldots,x_{iG_c})\in\mathbb R_+^{G_c}$ denotes the simulated
core-gene expression vector for cell $i$ after growth-adjusted resampling,
$s_i\in\{1,\ldots,K_s\}$ its mechanistically predicted developmental state,
and $b_{ig}=\mathbb I[x_{ig}>0]$ the occurrence indicator for core gene $g$.
Real training-cell quantities are distinguished by the superscript
$\mathrm{real}$.

\subsection{M3: Marginal Expression Calibration}
\label{app:m3}

M3 corrects residual discrepancies in gene occurrence and expression
magnitude without modifying the developmental states predicted by M0.
The two corrections use different levels of conditioning:
occurrence rates and newly activated expression values are calibrated within
developmental state, whereas the quantile correction for existing positive
magnitudes is estimated gene-wise after pooling across states.

\paragraph{State-conditioned occurrence calibration.}
Let
\(
\mathcal I_s^{\mathrm{tr}}
=
\{i:s_i^{\mathrm{real}}=s\}
\)
denote the set of labeled training cells in developmental state $s$.
For each state $s$ and core gene $g$, the target occurrence probability is
\begin{equation}
    \pi_{sg}
    =
    \frac{1}{|\mathcal I_s^{\mathrm{tr}}|}
    \sum_{i\in\mathcal I_s^{\mathrm{tr}}}
    \mathbb I[x_{ig}^{\mathrm{real}}>0].
    \label{eq:m3_onrate}
\end{equation}
We also retain the state- and gene-specific empirical positive-expression pool
\begin{equation}
    \mathcal P_{sg}
    =
    \left\{
        x_{ig}^{\mathrm{real}}:
        i\in\mathcal I_s^{\mathrm{tr}},
        \ x_{ig}^{\mathrm{real}}>0
    \right\},
    \label{eq:m3_positive_pool}
\end{equation}
which is used when calibration activates an expression value that was zero in
the mechanistic prediction.

\paragraph{Gene-wise magnitude calibration.}
Magnitude calibration is performed separately for each core gene using
positive-expression values only, while pooling cells across developmental
states. For each observed training day $d$, let
$Q_{g,d}^{\mathrm{real},+}(u)$ and
$Q_{g,d}^{\mathrm{mech},+}(u)$ denote the empirical quantile functions of
the positive real and mechanistically simulated expression values for gene
$g$, respectively. At quantile levels
$u_m\in\{0.02,\ldots,0.98\}$ on a 49-point uniform grid, we compute
\begin{equation}
    \delta_g^{(d)}(u_m)
    =
    Q_{g,d}^{\mathrm{real},+}(u_m)
    -
    Q_{g,d}^{\mathrm{mech},+}(u_m).
    \label{eq:m3_quantile_delta}
\end{equation}
Mechanistic and real populations are compared only within the same
experimental arm.

The day-specific corrections are aggregated as
\begin{equation}
    \delta_g(u)
    =
    \sum_{d\in\mathcal D_{\mathrm{tr}}}
    \widetilde\omega_d\,
    \delta_g^{(d)}(u),
    \qquad
    \widetilde\omega_d
    =
    \frac{\sqrt{n_d}}
    {\sum_{d'\in\mathcal D_{\mathrm{tr}}}\sqrt{n_{d'}}},
    \label{eq:m3_pooled_delta}
\end{equation}
where $\mathcal D_{\mathrm{tr}}$ is the set of observed training days and
$n_d$ is the number of training cells used at day $d$.
The pooled correction is linearly interpolated between grid points and held
constant outside the grid; genes with insufficient positive observations use
$\delta_g\equiv0$. The square-root weighting gives greater weight to better-sampled days while
preventing differences in cell count from dominating the pooled correction.

The correction is applied only to mechanistically predicted positive entries.
For a simulated cell with $x_{ig}>0$, let $R_{ig}^{+}$ denote the rank of
$x_{ig}$ among the positive simulated values for gene $g$ in the corresponding
population, and let $N_g^{+}$ denote the number of such positive values. We
define
\begin{equation}
    u_{ig}^{+}
    =
    \frac{R_{ig}^{+}-\tfrac12}{N_g^{+}},
    \qquad
    \widetilde{x}_{ig}
    =
    \max\left\{
        0,\,
        x_{ig}+\delta_g(u_{ig}^{+})
    \right\},
    \qquad x_{ig}>0.
    \label{eq:m3_apply_qm}
\end{equation}
Thus, occurrence and positive-expression magnitude are calibrated separately:
$\pi_{sg}$ controls the state-conditioned probability of expression, whereas
$\delta_g$ aligns the conditional positive-expression distribution. In the controlled conditioning experiment, the same M3 procedure
is applied to both mechanistic and data-driven Stage-1 outputs.
The gene-wise magnitude correction is fitted separately using
each predictor's own training-day outputs and the corresponding
real training populations.

\paragraph{Combining occurrence and magnitude calibration.}
For each simulated cell and gene, M3 first draws a calibrated occurrence
indicator
\begin{equation}
    b_{ig}^{\mathrm{M3}}
    \sim
    \operatorname{Bernoulli}(\pi_{s_i g}).
    \label{eq:m3_bernoulli}
\end{equation}
The calibrated expression is then
\begin{equation}
x_{ig}^{\mathrm{M3}}
=
\begin{cases}
    \widetilde{x}_{ig},
    & b_{ig}=1,\;b_{ig}^{\mathrm{M3}}=1,\\[2pt]
    \zeta_{ig},\quad
    \zeta_{ig}\sim\operatorname{Unif}(\mathcal P_{s_i g}),
    & b_{ig}=0,\;b_{ig}^{\mathrm{M3}}=1,\\[2pt]
    0,
    & b_{ig}^{\mathrm{M3}}=0.
\end{cases}
\label{eq:m3_combine}
\end{equation}
Here $\operatorname{Unif}(\mathcal P_{sg})$ denotes uniform sampling from the
finite empirical pool $\mathcal P_{sg}$.
Thus, positive entries that remain active retain their corrected mechanistic
magnitudes, newly activated entries receive values from the corresponding
state- and gene-specific training pool, and inactive entries are set to zero.

M3 therefore combines state-conditioned occurrence calibration with a
gene-wise magnitude correction pooled across developmental states.
Because the occurrence indicators are sampled independently across genes,
however, M3 does not by itself recover multigene occurrence dependence.

\paragraph{States absent from the training window.}
M3 calibrates a state only when the training window contains cells of that state. For a state with no
training cells there are no statistics to calibrate against, so M3 leaves the mechanistically simulated
core-gene values of the cells routed into it unchanged. This occurs only on WOT-MEF split A, whose training
window contains no IPS, Trophoblast or Neural cells; 5.7\% of its forecast
cells (9 IPS, 163 Trophoblast) keep their simulated values. The generator has not observed these states
during training, which remains a limitation for states that first appear after the training window.

\subsection{Training-Split Isolation and Forecasting Interface}
\label{app:calibration_summary}

For each forecasting split, M0 is re-estimated using only the observed training
days for that split.
The growth-adjusted simulated population is resampled before M3 is applied, and the calibration is fitted
exclusively from labeled training-day cells.
The complete forecasting branch is therefore
\begin{equation}
    \mathrm{M0}
    \rightarrow
    \text{growth-adjusted resampling}
    \rightarrow
    \mathrm{M3}
    \rightarrow
    (\vx^{\mathrm{M3}},s),
    \label{eq:calibration_pipeline}
\end{equation}
with no access to the held-out forecast population during mechanistic fitting,
calibration, or simulation.

\clearpage

\section{Implementation Details}
\label{app:implementation}

\subsection{Data, Preprocessing, and Temporal Splits}
\label{app:data}

\paragraph{WOT-MEF.}
We use the Waddington-OT MEF-to-iPSC reprogramming time course
\citep{schiebinger2019wot} and restrict all experiments to the Dox+2i arm;
the serum arm is excluded so that each split represents a single protocol
trajectory. After restricting to cells with state annotations where required,
the dataset contains $83{,}407$ cells.

We use the provided $\log(1+x)$ normalized expression matrix rather than raw
UMI counts. Consequently, dispersion-based burst calibration from raw counts is
not available for WOT-MEF; the reported mechanistic model instead uses the
shared burst prior described in Section~\ref{sec:mechanism}.
The transcriptome is partitioned into two disjoint blocks: $G_c=41$ core
regulatory genes used by the mechanistic model and $G_r=2000$ downstream target
genes selected from the dataset's highly variable genes.

\paragraph{Blind temporal evaluation.}
All main evaluations are strict temporal extrapolations: models are fitted only
to observations at or before a cutoff and evaluated on a later unseen
population. We use four rolling splits:
\begin{center}
\small
\begin{tabular}{llcc}
\toprule
\textbf{Split} & \textbf{Training window} & \textbf{Target} &
\textbf{State-label coverage} \\
\midrule
A & $\leq$ D8   & D9    & 51.7\% \\
B & $\leq$ D9.5 & D10.5 & 86.0\% \\
C & $\leq$ D12  & D15   & 99.6\% \\
D & $\leq$ D16  & D18   & 99.7\% \\
\bottomrule
\end{tabular}
\end{center}
The lower state-label coverage at D9 reflects the annotations available in the
original dataset and affects only state-dependent analyses.

Table~\ref{tab:state_coverage} reports, for all three datasets and every split, the number of training
cells of each state and the state composition of each read-out day.

\begin{table}[t]
\caption{State coverage of each temporal split (2{,}000-gene data): number of cells of each state in the training window
(summed over the training days) and the fraction of cells in that state on each read-out day.
}
\label{tab:state_coverage}
\begin{center}
\small
\begin{tabular}{lrrr}
\hline
\textbf{iPSC-CM} & Training cells & Day 11 & Day 15\\
\hline
IPSC & 39{,}628 & 0.2\% & 0.1\%\\
MES & 54{,}889 & 0.6\% & 0.3\%\\
CMES & 19{,}124 & 0.0\% & 0.0\%\\
PROG & 28{,}194 & 14.3\% & 14.0\%\\
CM & 7{,}718 & 24.9\% & 30.1\%\\
CF & 14{,}882 & 59.9\% & 55.4\%\\
\hline
\end{tabular}
\quad
\begin{tabular}{lrrr}
\hline
\textbf{SC-islet} & Training cells & Day 6 & Day 7\\
\hline
Prog & 22{,}032 & 46.6\% & 43.0\%\\
EndoProg & 4{,}510 & 4.2\% & 3.6\%\\
EndoPrec & 6{,}732 & 12.3\% & 11.3\%\\
SCbeta & 1{,}609 & 12.1\% & 12.3\%\\
SCec & 1{,}778 & 14.7\% & 18.7\%\\
SCalpha & 3{,}170 & 8.0\% & 8.8\%\\
SSTHhex & 1{,}459 & 2.1\% & 2.3\%\\
\hline
\end{tabular}
\\[6pt]
\resizebox{\textwidth}{!}{%
\begin{tabular}{lrrrrrrrr}
\hline
\textbf{WOT-MEF} & \multicolumn{2}{c}{Split A (Day 9)} & \multicolumn{2}{c}{Split B (Day 10.5)} & \multicolumn{2}{c}{Split C (Day 15)} & \multicolumn{2}{c}{Split D (Day 18)}\\
State & Train & Read-out & Train & Read-out & Train & Read-out & Train & Read-out\\
\hline
Stromal & 28 & 24.6\% & 1{,}027 & 75.0\% & 3{,}362 & 16.1\% & 4{,}573 & 15.4\%\\
MET & 5{,}447 & 53.4\% & 6{,}260 & 11.7\% & 6{,}499 & 0.0\% & 6{,}499 & 0.0\%\\
IPS & \textbf{0} & 0.0\% & 2 & 3.3\% & 466 & 81.1\% & 9{,}735 & 81.7\%\\
Trophoblast & \textbf{0} & 1.1\% & 19 & 2.6\% & 575 & 2.0\% & 689 & 2.0\%\\
Neural & \textbf{0} & 0.0\% & \textbf{0} & 0.1\% & 12 & 0.3\% & 27 & 0.2\%\\
Epithelial & 150 & 20.8\% & 451 & 7.3\% & 669 & 0.6\% & 712 & 0.7\%\\
\hline
\end{tabular}}
\end{center}
\end{table}

Every fitted component---including M0 parameters, M3 calibration,
conditional generators, normalization statistics, and PCA/scaler bases used
for evaluation---is estimated independently from the corresponding split's
training window. No held-out target population enters model fitting or
calibration. For horizon analyses, a single model fit is evaluated at multiple
subsequent times so that forecast distance varies while the training data
remain fixed.

\subsection{External Baselines}
\label{app:baselines}

We evaluate the released implementations of scNODE
\citep{zhang2024scnode}, scIMF \citep{jiang2026scimf}, and LGP-OT
\citep{balik2026modeling},  using only data-loading adapters required to apply the same temporal splits and the same
core-plus-downstream evaluation panel (2{,}033, 2{,}045 and 2{,}041 genes for iPSC-CM, SC-islet and
WOT-MEF). Each baseline is trained with four random seeds per split, and Table~1 reports the mean
$\pm$ SD across seeds.
\begin{itemize}
    \item scNODE: latent dimension 50, drift network [50, 50], 100 iterations per epoch, batch size 32,
    learning rate $10^{-3}$, 200 pretraining iterations, and 2000 simulated cells. The reference
    configuration (10 epochs) under-fits these data, so the number of epochs is selected by early
    stopping on 5\% of the cells of the last two training days.
    \item scIMF: neural SDE in a 50-dimensional PCA space fitted on training cells only; 3000 epochs, keeping the checkpoint with the lowest training loss, and 3000 generated cells.
    \item LGP-OT: latent dimension 32, decoder width 50, $M = 10$ basis functions, at most 1250 epochs
    with early stopping on its own validation split, batch size 256, learning rate $10^{-3}$, and 2000
    simulated cells.
\end{itemize}

The headline MeCoGen model uses
$\lambda_{\mathrm{OT}}=0$ and therefore requires no transport-regularization
hyperparameter selection.
All baselines use the released implementations with the authors' reference hyperparameters listed above,
together with training-only model selection: LGP-OT early-stops on its own validation split, scIMF keeps the
checkpoint with the lowest training loss, and scNODE, whose reference schedule of 10 epochs under-fits these
data, is early-stopped on 5\% of the cells of the last two training days. Alternative latent dimensions
(scNODE 25 and 100, LGP-OT 16 and 64, scIMF 20 and 100) did not change the comparison with MeCoGen in a check
on iPSC-CM with 200 downstream genes.
For the controlled conditioning experiment, scNODE is additionally trained
only on the $G_c$ core genes and paired with a gradient-boosted classifier
$p(s\mid\vx)$ fitted on training-day cells. This produces the data-driven
structured condition while leaving the downstream MeCoGen generator unchanged.

\subsection{Evaluation Metrics}
\label{app:metrics}

We evaluate complementary aspects of marginal, sparsity, joint-distribution,
and transport fidelity.
Let
\(
\widehat{\mathcal Y}
=
\{\widehat{\vy}_i\}_{i=1}^{n}
\)
and
\(
\mathcal Y
=
\{\vy_j\}_{j=1}^{m}
\)
denote generated and real target populations, respectively, over $G$ evaluated
genes.

\paragraph{Marginal and sparsity metrics.}
For each gene $g$, let
$\widehat F_g$ and $F_g$ denote the empirical cumulative distribution
functions of generated and real expression.
We report the mean two-sample Kolmogorov--Smirnov statistic
\begin{equation}
    \operatorname{KS}
    =
    \frac{1}{G}
    \sum_{g=1}^{G}
    \sup_x
    \left|
        \widehat F_g(x)-F_g(x)
    \right|.
    \label{eq:app_ks}
\end{equation}
To assess preservation of expression sparsity, we define the per-gene
zero fraction as
\[
    z_g(\mathcal Y)
    =
    \frac{1}{m}
    \sum_{j=1}^{m}
    \mathbf 1[y_{j,g}=0],
\]
and report the mean absolute zero-fraction error
\begin{equation}
    E_{\mathrm{zero}}
    =
    \frac{1}{G}
    \sum_{g=1}^{G}
    \left|
        z_g(\widehat{\mathcal Y})
        -
        z_g(\mathcal Y)
    \right|.
    \label{eq:app_zero}
\end{equation}
Positive-only variants are computed analogously after restricting each gene to
its expressed entries.

\paragraph{Maximum mean discrepancy.}
Joint distribution fidelity is measured using the squared maximum mean
discrepancy
\begin{equation}
\begin{aligned}
    \operatorname{MMD}^2
    =&\;
    \frac{1}{n(n-1)}
    \sum_{i\neq i'}
    k(\widehat{\vy}_i,\widehat{\vy}_{i'})
    +
    \frac{1}{m(m-1)}
    \sum_{j\neq j'}
    k(\vy_j,\vy_{j'})
    \\
    &-
    \frac{2}{nm}
    \sum_{i=1}^{n}
    \sum_{j=1}^{m}
    k(\widehat{\vy}_i,\vy_j),
\end{aligned}
\label{eq:app_mmd}
\end{equation}
using the Gaussian kernel
\begin{equation}
    k(\vy,\vy')
    =
    \exp\!\left(
        -\frac{\|\vy-\vy'\|_2^2}{2\sigma^2}
    \right).
    \label{eq:app_mmd_kernel}
\end{equation}
The bandwidth $\sigma$ is set to $1.0\times$ the median pairwise-distance
heuristic computed from the real target population, and the same convention is
used across the three datasets in the main benchmark.
Additional bandwidth sweeps assess sensitivity to local versus global
distributional structure.

\paragraph{Energy distance.}
We additionally report the empirical Energy distance
\begin{equation}
\begin{aligned}
    \operatorname{Energy}
    =&\;
    \frac{2}{nm}
    \sum_{i=1}^{n}
    \sum_{j=1}^{m}
    \|\widehat{\vy}_i-\vy_j\|_2
    \\
    &-
    \frac{1}{n^2}
    \sum_{i=1}^{n}
    \sum_{i'=1}^{n}
    \|\widehat{\vy}_i-\widehat{\vy}_{i'}\|_2
    -
    \frac{1}{m^2}
    \sum_{j=1}^{m}
    \sum_{j'=1}^{m}
    \|\vy_j-\vy_{j'}\|_2 .
\end{aligned}
\label{eq:app_energy}
\end{equation}
Energy distance is evaluated in the pooled expression representation.
Where reported, standardized variants use gene-wise statistics fitted under the
corresponding evaluation protocol.

MMD and Energy are computed on the pooled core-plus-downstream panel. For SC-islet and WOT-MEF both are
divided by the panel width (SC-islet Energy is reported $\times 10^3$), and for WOT-MEF Energy is computed
on gene-wise standardized expression, with the standardization fitted on the training days.

\paragraph{Transport metrics.}
Transport quantities are computed using \texttt{geomloss}
\citep{feydy2019interpolating} in double precision with debiasing enabled.
For empirical measures
\[
    \widehat{\mu}
    =
    \frac{1}{n}\sum_{i=1}^{n}\delta_{\widehat{\vy}_i},
    \qquad
    \mu
    =
    \frac{1}{m}\sum_{j=1}^{m}\delta_{\vy_j},
\]
we first define the entropically regularized transport cost
\begin{equation}
    \operatorname{OT}_{\varepsilon,2}(\alpha,\beta)
    =
    \min_{\pi\in\Pi(\alpha,\beta)}
    \left\{
        \int \frac{1}{2}\|\vy-\vy'\|_2^2
        \,d\pi(\vy,\vy')
        +
        \varepsilon\,
        \mathrm{KL}\!\left(
            \pi\,\middle\|\,\alpha\otimes\beta
        \right)
    \right\},
    \label{eq:app_entropic_ot}
\end{equation}
where $\Pi(\alpha,\beta)$ denotes the set of couplings with marginals
$\alpha$ and $\beta$.
The debiased Sinkhorn divergence is then
\begin{equation}
\begin{aligned}
    S_{\varepsilon,2}(\alpha,\beta)
    =&\;
    \operatorname{OT}_{\varepsilon,2}(\alpha,\beta)
    -\frac{1}{2}\operatorname{OT}_{\varepsilon,2}(\alpha,\alpha) \\
    &-\frac{1}{2}\operatorname{OT}_{\varepsilon,2}(\beta,\beta).
\end{aligned}
\label{eq:app_sinkhorn_divergence}
\end{equation}

The debiased Sinkhorn divergence with squared Euclidean cost approximates half the squared Wasserstein
distance; we therefore report the distance
\begin{equation}
W_2^{\mathrm{Sink}} = \sqrt{2\, S_{\varepsilon,2}(\hat{\mu}, \mu)},
\end{equation}
which has the units of expression.

\paragraph{Sample sizes and uncertainty.}
MeCoGen and scIMF generate 3{,}000 cells per read-out and scNODE and LGP-OT 2{,}000. MMD, Energy and
$W_2$ compare them with up to 3{,}000 real cells drawn with a fixed seed; KS and zero-fraction error use
all real cells of the read-out day. All generated values are clipped at zero before scoring. Unless
stated otherwise, results are mean $\pm$ SD over four independent training seeds, each averaged over
three generation seeds.

\paragraph{Real--Split calibration.}
To characterize the finite-sample scale of each metric, the real target
population is partitioned into two disjoint subsets and evaluated through the
same scoring pipeline.
We refer to this empirical reference as \emph{Real--Split}; it is a calibration
reference rather than a mathematical lower bound.

For transport geometry, we additionally report the target-wise deviation from
the corresponding Real--Split reference,
\begin{equation}
    \Delta W_2^{(m)}
    =
    \frac{1}{|\mathcal T|}
    \sum_{t\in\mathcal T}
    \left|
        W_{2,t}^{(m)}
        -
        W_{2,t}^{\mathrm{Real\text{-}Split}}
    \right|,
    \label{eq:app_delta_w2}
\end{equation}
where $\mathcal T$ denotes the set of forecast targets for the corresponding
dataset.
This distinction is useful because a model can attain a smaller raw transport
distance through variance contraction or centralization while deviating more
from the empirical geometry of independently sampled real populations.
\subsection{Optimization and Compute}
\label{app:optimization}

The occurrence diffusion and magnitude flow are trained with Adam and cosine
learning-rate annealing; architecture- and model-specific settings are provided
in Appendix~\ref{app:generator}.
Mechanistic parameters are refitted for each temporal split using only the
corresponding training observations, with warm starts used where applicable.

\paragraph{Compute.}
Experiments were run on NVIDIA B200 GPUs.
A complete MeCoGen fit, including mechanistic calibration and both downstream
generative models, requires on the order of minutes per split; baseline
runtimes range from approximately one to forty minutes depending on the method.

\paragraph{Scalability.}
Stage-2 training time grows sublinearly with the number of downstream genes. On iPSC-CM, with identical
schedules ($6\times10^4$ occurrence-diffusion and $3\times10^4$ flow-matching steps) on one NVIDIA B200 GPU,
the occurrence diffusion trains in 43\,s with 200 downstream genes and 77\,s with 2{,}000, and the magnitude
flow in 25\,s and 45\,s, i.e.\ about $1.8\times$ for a tenfold increase in genes (WOT-MEF at 2{,}000 genes:
76\,s and 46\,s; SC-islet, with shorter schedules: 38\,s and 30\,s). Generating 3{,}000 cells with 2{,}000
downstream genes takes about 4\,s on 16 CPU cores. The mechanistic Stage 1 and its calibration operate only
on the core genes and do not depend on the number of downstream genes.

\clearpage
\section{SC-islet Leave-One-Timepoint-Out Robustness}
\label{app:loto}

To test sensitivity to the temporal split, we perform leave-one-timepoint-out
(LOTO) evaluation on SC-islet.
For each target day D2--D7, the corresponding population is removed and each
model is refit using the remaining permitted observations.
D2--D6 are interpolation tasks because observations remain available on both
sides of the held-out day, whereas D7 additionally tests extrapolation beyond
the final training time.

Table~\ref{tab:loto} compares MeCoGen with the same three external
baselines used in the main benchmark.
MeCoGen achieves the lowest MMD, Energy, mean KS, and zero-fraction error among
the four methods at every held-out day.
The advantage therefore persists across substantially different temporal
splits and remains present at D7, where prediction requires genuine
out-of-time extrapolation.

For full-gene $W_2$, we additionally report two empirical real--real
references.
\emph{Real-Split} compares two disjoint subsets of cells from the same
differentiation and measures finite-sample variability, whereas
\emph{Real-Rep.} compares independent differentiation replicates at the same
day and additionally captures between-replicate biological and experimental
variation.
MeCoGen remains close to these empirical transport scales across the LOTO
experiments, whereas the three external baselines consistently obtain raw
$W_2$ values substantially below both real--real references.
Together with their larger MMD, Energy, KS, and sparsity errors, this reproduces
the metric discrepancy observed in the main benchmark and shows that it is not
specific to a single temporal split.

\begin{table}[t]
\caption{
Leave-one-timepoint-out (LOTO) robustness on SC-islet. Each column denotes the held-out target day.
LOTO-D2--D6 withhold an intermediate time point while retaining observations on both sides, whereas LOTO-D7
withholds the final time point and therefore requires temporal extrapolation. MMD, Energy, KS, and Zero are
evaluated on the full 2{,}045-gene core-plus-downstream expression space; MMD and Energy are divided by the
panel width and reported $\times 10^3$, as for SC-islet in Table~1. Values are means over three generation
seeds from a single fitted model (scIMF: one sample); per-fold $W_2$ values are from a single generation seed.
$W_2$ denotes the same full-gene Sinkhorn distance used in Table~1. Real-Rep.\ compares independent
differentiation replicates at the same day, and Real-Split compares two disjoint subsets of the same
differentiation. Lower is better for MMD, Energy, KS, and Zero; raw $W_2$ is interpreted relative to the
real-data references.
}
\label{tab:loto}
\begin{center}
\small
\begin{tabular}{llrrrrrr}
\hline
\textbf{Metric} & \textbf{Method} & \textbf{D2} & \textbf{D3} & \textbf{D4} & \textbf{D5} & \textbf{D6} & \textbf{D7}\\
\hline
Energy$\times10^3$ & MeCoGen & \textbf{0.10} & \textbf{0.43} & \textbf{0.15} & \textbf{0.10} & \textbf{0.21} & \textbf{0.16}\\
 & scIMF & 0.92 & 0.85 & 0.82 & 0.80 & 0.73 & 0.72\\
 & scNODE & 0.97 & 0.85 & 0.79 & 0.80 & 0.69 & 0.77\\
 & LGP-OT & 1.02 & 0.89 & 0.89 & 0.88 & 0.89 & 1.05\\
\hline
MMD$\times10^3$ & MeCoGen & \textbf{0.0019} & \textbf{0.0082} & \textbf{0.0025} & \textbf{0.0018} & \textbf{0.0037} & \textbf{0.0028}\\
 & scIMF & 0.0086 & 0.0100 & 0.0069 & 0.0067 & 0.0065 & 0.0062\\
 & scNODE & 0.0091 & 0.0097 & 0.0065 & 0.0068 & 0.0059 & 0.0065\\
 & LGP-OT & 0.0089 & 0.0098 & 0.0075 & 0.0070 & 0.0077 & 0.0093\\
\hline
mean KS & MeCoGen & \textbf{0.144} & \textbf{0.215} & \textbf{0.185} & \textbf{0.171} & \textbf{0.186} & \textbf{0.182}\\
 & scIMF & 0.631 & 0.662 & 0.612 & 0.597 & 0.618 & 0.618\\
 & scNODE & 0.633 & 0.656 & 0.607 & 0.595 & 0.605 & 0.618\\
 & LGP-OT & 0.607 & 0.637 & 0.582 & 0.574 & 0.598 & 0.600\\
\hline
Zero & MeCoGen & \textbf{0.046} & \textbf{0.109} & \textbf{0.062} & \textbf{0.045} & \textbf{0.068} & \textbf{0.066}\\
 & scIMF & 0.626 & 0.657 & 0.608 & 0.592 & 0.615 & 0.615\\
 & scNODE & 0.628 & 0.652 & 0.604 & 0.588 & 0.603 & 0.615\\
 & LGP-OT & 0.598 & 0.630 & 0.576 & 0.568 & 0.592 & 0.588\\
\hline
Full-gene $W_2$ & Real-Rep. & 26.86 & 26.23 & 26.20 & 26.53 & 26.90 & 26.39\\
 & Real-Split & 26.55 & 24.88 & 26.17 & 26.38 & 26.10 & 26.07\\
 & MeCoGen & 27.63 & 28.59 & 28.32 & 28.10 & 28.45 & 28.34\\
 & scIMF & 19.80 & 18.76 & 19.25 & 19.29 & 19.21 & 19.21\\
 & scNODE & 20.10 & 19.06 & 19.56 & 19.62 & 19.57 & 19.68\\
 & LGP-OT & 19.69 & 18.67 & 19.40 & 19.45 & 19.41 & 19.76\\
\hline
\end{tabular}
\end{center}
\end{table}

\clearpage

\section{Additional Qualitative and Diagnostic Results}
\label{app:additional_results}

This appendix reports additional robustness and diagnostic
results, including performance across the four WOT-MEF
rolling forecasts, post-generation sparsity calibration of
baseline predictions, and gene-stratified accuracy on iPSC-CM.
Unless otherwise stated, the iPSC-CM analyses use training
days 0, 1, 3, 5, and 7 and held-out forecast days 11 and 15,
with 2{,}000 downstream genes.

\subsection{WOT-MEF Results Across Rolling Forecasts}
\label{app:wot_per_split}

Table~\ref{tab:wot_per_split} disaggregates the WOT-MEF results across the
four rolling out-of-time forecasts used in Table~1. MeCoGen consistently
improves MMD, Energy distance, mean KS, and zero-fraction error across all
four forecast targets, showing that the aggregate results are not driven by
a single temporal split.

\begin{table}[t]
\caption{
WOT-MEF forecasting performance across individual rolling temporal splits (2{,}000 downstream genes).
Each column corresponds to a separately fitted model evaluated at its held-out future target. Mean $\pm$ SD
over four training seeds. MMD is divided by the panel width and reported $\times 10^3$, and Energy is computed
on standardized expression, as in Table~1. Lower is better for all metrics; best in bold.
}
\label{tab:wot_per_split}
\begin{center}
\small
\resizebox{\textwidth}{!}{
\begin{tabular}{llrrrr}
\hline
\textbf{Metric} & \textbf{Method} & $\leq$D8$\rightarrow$D9 & $\leq$D9.5$\rightarrow$D10.5 & $\leq$D12$\rightarrow$D15 & $\leq$D16$\rightarrow$D18\\
\hline
MMD$\times10^3$ & MeCoGen & \textbf{0.0094 $\pm$ 0.0006} & \textbf{0.0071 $\pm$ 0.0008} & \textbf{0.0068 $\pm$ 0.0002} & \textbf{0.0099 $\pm$ 0.0006}\\
 & scIMF & 0.0276 $\pm$ 0.0002 & 0.0162 $\pm$ 0.0002 & 0.0247 $\pm$ 0.0002 & 0.0176 $\pm$ 0.0001\\
 & scNODE & 0.0595 $\pm$ 0.0006 & 0.0177 $\pm$ 0.0005 & 0.0256 $\pm$ 0.0003 & 0.0345 $\pm$ 0.0019\\
 & LGP-OT & 0.0682 $\pm$ 0.0069 & 0.0157 $\pm$ 0.0013 & 0.0211 $\pm$ 0.0013 & 0.0294 $\pm$ 0.0033\\
\hline
Energy & MeCoGen & \textbf{4.222 $\pm$ 0.176} & \textbf{2.909 $\pm$ 0.307} & \textbf{3.034 $\pm$ 0.134} & \textbf{4.340 $\pm$ 0.099}\\
 & scIMF & 20.487 $\pm$ 0.222 & 13.059 $\pm$ 0.135 & 16.749 $\pm$ 0.139 & 13.378 $\pm$ 0.130\\
 & scNODE & 31.918 $\pm$ 1.045 & 13.142 $\pm$ 1.016 & 16.628 $\pm$ 0.313 & 20.965 $\pm$ 0.637\\
 & LGP-OT & 30.504 $\pm$ 2.879 & 12.812 $\pm$ 0.746 & 16.380 $\pm$ 1.079 & 18.581 $\pm$ 1.506\\
\hline
KS & MeCoGen & \textbf{0.185 $\pm$ 0.005} & \textbf{0.134 $\pm$ 0.007} & \textbf{0.159 $\pm$ 0.006} & \textbf{0.193 $\pm$ 0.008}\\
 & scIMF & 0.571 $\pm$ 0.002 & 0.540 $\pm$ 0.001 & 0.598 $\pm$ 0.001 & 0.544 $\pm$ 0.001\\
 & scNODE & 0.548 $\pm$ 0.012 & 0.508 $\pm$ 0.012 & 0.585 $\pm$ 0.002 & 0.504 $\pm$ 0.011\\
 & LGP-OT & 0.475 $\pm$ 0.008 & 0.477 $\pm$ 0.015 & 0.580 $\pm$ 0.009 & 0.512 $\pm$ 0.017\\
\hline
Zero & MeCoGen & \textbf{0.103 $\pm$ 0.002} & \textbf{0.090 $\pm$ 0.006} & \textbf{0.118 $\pm$ 0.008} & \textbf{0.127 $\pm$ 0.016}\\
 & scIMF & 0.422 $\pm$ 0.000 & 0.500 $\pm$ 0.000 & 0.571 $\pm$ 0.001 & 0.455 $\pm$ 0.001\\
 & scNODE & 0.314 $\pm$ 0.009 & 0.477 $\pm$ 0.011 & 0.550 $\pm$ 0.002 & 0.346 $\pm$ 0.015\\
 & LGP-OT & 0.249 $\pm$ 0.023 & 0.424 $\pm$ 0.014 & 0.549 $\pm$ 0.006 & 0.363 $\pm$ 0.025\\
\hline
\end{tabular}}
\end{center}
\end{table}

\subsection{Baselines with calibrated sparsity}
\label{app:sparsity_control}
The external baselines produce almost no exact zeros (Table~1, Zero column). To test whether MeCoGen's
advantage is explained by this difference alone, we calibrated the sparsity of each baseline after
generation: for every gene, the lowest generated values are set to zero so that the gene's zero fraction
matches either the last training day (``train'') or, as an upper bound for the baselines, the real held-out
day (``oracle''). Table~\ref{tab:sparsity_control} reports the results on iPSC-CM.

Calibration lowers the baselines' KS from about 0.70 to 0.22 but does not improve MMD and only partly
improves Energy: every calibrated baseline remains 4.8--5.9$\times$ worse than MeCoGen in MMD and
7--9$\times$ worse in Energy, even when the zero fractions are set to those of the held-out day. Substantial discrepancies remain in the positive-value distributions after sparsity calibration (oracle positive-only KS 0.904--0.915, compared with 0.364 for MeCoGen). The gap to MeCoGen is therefore not explained by the absence of zeros alone: the baselines
also misplace the expressed values themselves.

\begin{table}[ht]
\caption{
Baselines with calibrated sparsity on iPSC-CM
(2{,}000 downstream genes, D11/D15; same scoring as
Table~\ref{tab:main_results}).
``Train'' sets each gene's zero fraction to that of the last training day, and ``oracle'' to that of the real held-out day.
Positive-only KS compares the expressed entries of each gene.
Values are mean $\pm$ SD across the same four training seeds
used in Table~\ref{tab:main_results}, with one generation seed
per training seed; Table~\ref{tab:main_results} averages three
generation seeds per training seed.
MMD values are reported as $\times 10^3$.
The Zero column only confirms the sparsity calibration
and is not used for model comparison.
}
\label{tab:sparsity_control}
\begin{center}
\small
\resizebox{\textwidth}{!}{
\begin{tabular}{llrrrrr}
\hline
\textbf{Method} & \textbf{Zero handling}
& \textbf{MMD}$\downarrow$ & \textbf{Energy}$\downarrow$ & \textbf{KS}$\downarrow$ & \textbf{Zero}
& \textbf{Positive-only KS}$\downarrow$\\
\hline
\textbf{MeCoGen} & --
& \textbf{6.06 $\pm$ 0.67} & \textbf{0.258 $\pm$ 0.028} & \textbf{0.114 $\pm$ 0.007} & 0.050 $\pm$ 0.013
& \textbf{0.364 $\pm$ 0.004}\\
\hline
scIMF & native & 24.05 $\pm$ 0.16 & 2.323 $\pm$ 0.016 & 0.728 $\pm$ 0.001 & 0.710 $\pm$ 0.001 & 0.926 $\pm$ 0.000\\
      & train  & 30.13 $\pm$ 0.06 & 1.884 $\pm$ 0.004 & 0.219 $\pm$ 0.000 & 0.029 $\pm$ 0.000 & 0.906 $\pm$ 0.000\\
      & oracle & 29.19 $\pm$ 0.07 & 1.840 $\pm$ 0.004 & 0.217 $\pm$ 0.000 & 0.000 $\pm$ 0.000 & 0.904 $\pm$ 0.000\\
\hline
scNODE & native & 31.39 $\pm$ 3.10 & 2.590 $\pm$ 0.095 & 0.700 $\pm$ 0.004 & 0.678 $\pm$ 0.004 & 0.925 $\pm$ 0.003\\
       & train  & 33.05 $\pm$ 0.38 & 2.052 $\pm$ 0.028 & 0.221 $\pm$ 0.001 & 0.029 $\pm$ 0.000 & 0.910 $\pm$ 0.003\\
       & oracle & 31.92 $\pm$ 0.32 & 2.006 $\pm$ 0.032 & 0.219 $\pm$ 0.001 & 0.000 $\pm$ 0.000 & 0.909 $\pm$ 0.003\\
\hline
LGP-OT & native & 30.88 $\pm$ 0.44 & 2.846 $\pm$ 0.062 & 0.706 $\pm$ 0.004 & 0.682 $\pm$ 0.005 & 0.932 $\pm$ 0.004\\
       & train  & 36.00 $\pm$ 1.82 & 2.262 $\pm$ 0.144 & 0.226 $\pm$ 0.002 & 0.030 $\pm$ 0.000 & 0.917 $\pm$ 0.006\\
       & oracle & 35.37 $\pm$ 1.89 & 2.236 $\pm$ 0.146 & 0.224 $\pm$ 0.002 & 0.002 $\pm$ 0.000 & 0.915 $\pm$ 0.005\\
\hline
\end{tabular}}
\end{center}
\end{table}

\subsection{Accuracy across genes with different expression characteristics}
\label{app:pergene}
To test whether the improvement is confined to a particular type of gene, we grouped the 2{,}000 downstream
genes of iPSC-CM by characteristics of the real held-out populations and compared the per-gene KS statistic
within each group (Table~\ref{tab:pergene}). Mean expression and zero fraction are computed on the read-out
day; temporal change is the absolute difference between the read-out-day mean and the last-training-day
(day 7) mean, divided by the pooled standard deviation plus 0.05. Tertiles are pooled over days 11 and 15,
so each gene contributes once per read-out day. The gene panel separates the 200 top-ranked highly variable
genes from the remaining 1{,}800.

MeCoGen attains the lowest KS in every group. The baselines are least accurate on sparse, lowly expressed
genes (KS $\approx$ 0.8), largely because they do not produce zeros, yet MeCoGen remains more than three times
more accurate on the least sparse, most highly expressed third (0.16 vs.\ 0.54). MeCoGen is least accurate
on the genes that change most after the training window (0.14 vs.\ 0.12), as expected for extrapolation, and
its accuracy on the 1{,}800 lower-ranked genes is no worse than on the 200 top-ranked ones.

\begin{table}[ht]
\caption{Mean per-gene KS on iPSC-CM (2{,}000 downstream genes, days 11 and 15) grouped by gene
characteristics of the real held-out populations. Lower is better; best in bold. One training seed per
method (MeCoGen: the generator of Table~\ref{tab:conditioning}; baselines: the first seed of Table~1).}
\label{tab:pergene}
\begin{center}
\small
\begin{tabular}{llrrrr}
\hline
\textbf{Characteristic} & \textbf{Group} & \textbf{MeCoGen} & \textbf{scIMF} & \textbf{scNODE} & \textbf{LGP-OT}\\
\hline
Mean expression & low    & \textbf{0.100} & 0.862 & 0.793 & 0.834\\
                & medium & \textbf{0.115} & 0.783 & 0.761 & 0.771\\
                & high   & \textbf{0.159} & 0.541 & 0.541 & 0.542\\
\hline
Zero fraction   & low    & \textbf{0.159} & 0.541 & 0.542 & 0.545\\
                & medium & \textbf{0.115} & 0.782 & 0.760 & 0.769\\
                & high   & \textbf{0.101} & 0.861 & 0.792 & 0.831\\
\hline
Temporal change & low    & \textbf{0.116} & 0.763 & 0.744 & 0.756\\
                & medium & \textbf{0.117} & 0.754 & 0.728 & 0.744\\
                & high   & \textbf{0.141} & 0.669 & 0.623 & 0.647\\
\hline
Gene panel      & top-ranked 200      & \textbf{0.186} & 0.444 & 0.451 & 0.460\\
                & remaining 1{,}800   & \textbf{0.118} & 0.760 & 0.726 & 0.744\\
\hline
All genes       &        & \textbf{0.125} & 0.728 & 0.698 & 0.715\\
\hline
\end{tabular}
\end{center}
\end{table}

\end{document}